\documentclass[11pt,reqno]{amsart}
\PassOptionsToPackage{expansion=false}{microtype}
\usepackage[T1]{fontenc}
\usepackage{lmodern}
\usepackage{amsmath,amssymb,mathtools,booktabs,microtype}
\usepackage[hidelinks,bookmarksnumbered]{hyperref}
\hypersetup{pdfauthor={Hongfeng Wu and Li Zhu},
pdftitle={Low-Weight Codewords in Schur Products of Binary BCH Codes and Elliptic Curves with Full Rational 3-Torsion},
pdfsubject={Low weights, class numbers and reconstruction from minimum supports},
pdfkeywords={Schur products, binary BCH codes, Kloosterman sums, elliptic curves, rational three-torsion, minimum supports}}
\usepackage{bookmark}
\numberwithin{equation}{section}
\newtheorem{theorem}{Theorem}[section]
\newtheorem{proposition}[theorem]{Proposition}
\newtheorem{lemma}[theorem]{Lemma}
\newtheorem{corollary}[theorem]{Corollary}
\theoremstyle{definition}
\newtheorem{example}[theorem]{Example}
\newcommand{\F}{\mathbb F}
\newcommand{\Z}{\mathbb Z}
\newcommand{\Q}{\mathbb Q}
\newcommand{\K}{\mathbb F_Q}
\newcommand{\Hh}{\mathcal H}
\newcommand{\X}{\mathcal X}
\newcommand{\OO}{\mathcal O}
\newcommand{\EE}{\mathcal E}
\newcommand{\Cc}{\mathcal C}
\newcommand{\A}{\mathcal A}
\newcommand{\G}{\mathcal G}
\newcommand{\one}{\mathbf 1}
\newcommand{\ts}{\tau_*}
\newcommand{\ds}{\Delta_*}
\newcommand{\eps}{\varepsilon}
\newcommand{\pp}{\mathfrak p}
\newcommand{\Kl}{\operatorname{Kl}}
\newcommand{\Aut}{\operatorname{Aut}}
\newcommand{\End}{\operatorname{End}}
\newcommand{\Pic}{\operatorname{Pic}}
\newcommand{\Tr}{\operatorname{Tr}}
\newcommand{\wt}{\operatorname{wt}}
\newcommand{\ord}{\operatorname{ord}}
\newcommand{\disc}{\operatorname{disc}}
\newcommand{\rank}{\operatorname{rank}}
\newcommand{\low}{\mathcal W_{<}}
\newcommand{\edge}{\mathcal W_{=}}
\newcommand{\abs}[1]{\lvert#1\rvert}
\newcommand{\ncycle}{\Gamma}
\newcommand{\Di}{\Lambda}
\newcommand{\deltat}{\Delta_\tau}
\newcommand{\Efull}{\EE_3(K)}
\newcommand{\autd}{\Aut_{\mathrm{perm}}(D_m)}
\newcommand{\Min}{\mathcal M_m}
\newcommand{\Part}{\mathcal P_m}
\newcommand{\supp}{\operatorname{supp}}
\newcommand{\Dmin}{D_m^{\min}}
\DeclareMathOperator{\Stab}{Stab}
\allowdisplaybreaks[2]
\title[Low-weight codewords and rational three-torsion]{Low-Weight Codewords in Schur Products of Binary BCH Codes and Elliptic Curves with Full Rational \(3\)-Torsion}
\author{Hongfeng Wu}
\address{Hongfeng Wu, College of Science,\newline
\hspace*{\parindent}North China University of Technology, Beijing, China}
\email{whfmath@gmail.com}
\author{Li Zhu}
\address{Li Zhu, School of Mathematical Sciences,\newline
\hspace*{\parindent}Guizhou Normal University, Guiyang, China}
\email{lizhumath@pku.edu.cn}
\subjclass[2020]{Primary 94B15, 11T71. Secondary 11G20, 11T23, 14G15}
\keywords{Schur products, binary BCH codes, Kloosterman sums, elliptic curves,
rational three-torsion, minimum supports}
\date{}
\begin{document}
\lefthyphenmin=2
\righthyphenmin=3
\hyphenpenalty=180
\begin{abstract}
Let \(m\ge6\) satisfy \(m\equiv2\pmod4\), and set \(s=2^{m/2}\)
and \(N=(2^m-1)/3\). We determine the weights up to \(N-s\) and
their multiplicities for a family of Schur products of binary BCH
codes of length \(3N\). The minimum distance is
\((s-2)^2/3+2(m\bmod3)\).
For \(m\ge10\), cyclic orbits of nonzero words of weight below \(N-s\)
correspond bijectively to isomorphism classes over \(\mathbb F_{2^m}\)
of ordinary elliptic curves with full rational \(3\)-torsion and
Frobenius trace \(\tau>s\). The weight is \(N-(2s+\tau)/3\).
At \(N-s\), dihedral orbits correspond to all such classes without
the trace restriction. Class numbers give the multiplicities, and
ideal classes above two determine the Frobenius orbit lengths.
The minimum words span a proper subcode \(M\). For \(m\ge10\),
adjoining the multiplicative stabilizer of the Schur square of \(M\)
to \(M\) recovers the original code. In the same range, let \(S\)
be the support of a nonzero word of weight at most \(N-s\).
The parities of the intersections of \(S\) with its indexed
translates determine the associated \(j\)-invariant up to Galois
conjugacy.
\end{abstract}

\maketitle

\section{Introduction}\label{sec:intro}

We determine the minimum distance of a family of Schur products
of binary BCH codes studied by Ren, Gan, Dong and Li \cite{Ren}.
The distance is governed by the largest Frobenius trace among
ordinary elliptic curves with full rational \(3\)-torsion over
\(\F_{2^m}\), where the code length is \(2^m-1\). For \(m\ge10\)
we classify the low-weight words by the corresponding curves and
recover their \(j\)-invariants up to Galois conjugacy from
intersections of supports.

The minimum words span a proper subcode. Even with the dimension
and cyclic shift specified, three codes can share the same minimum
supports. Yet these supports determine a partition of the coordinates
into three blocks. Adjoining the block indicators to the minimum
span recovers the original Schur product.

At length \(2^{22}-1\), the \(461\,373\,330\) minimum words form
five orbits under the permutation automorphism group. Each orbit
corresponds to a Galois orbit of curves. If we join distinct orbits
connected by a rational \(5\)-isogeny, the four with endomorphism
ring of conductor three form a cycle and the fifth is isolated.
One intersection count distinguishes all five
(Example~\ref{ex:separation}).

\subsection{The codes and their low weights}
Throughout, we assume
\begin{equation}\label{eq:notation}
 m\ge6,\quad m\equiv2\pmod4,\quad Q=2^m,\quad
 s=2^{m/2}.
\end{equation}
Put \(K=\K\), \(n=Q-1\), \(N=n/3\), and fix a primitive element
\(\gamma\) of \(K\). For \(i\in\Z/n\Z\) write
\(Q_i=\{2^j i\bmod n\mid j\ge0\}\). Let \(\Cc(\delta)\) be the
binary BCH code with defining set \(T(\delta)=\bigcup_{|j|<\delta}Q_j\)
relative to \(\gamma\).
Since \(n\) is odd and \(T(\delta)=-T(\delta)\), each code is
reversible and meets its dual trivially. We study
\begin{equation}\label{eq:code}
 D_m=\Cc(\delta_1)\star\Cc(\delta_2),\qquad
 \delta_1=N,\qquad \delta_2=2^{m-3}+\frac{2^{m-2}-1}{5},
\end{equation}
where \(\star\) denotes the binary span of all componentwise products.
We write \(U^{\star2}=U\star U\) for the Schur square of a code \(U\).
The parameter \(\delta_2\) is integral because \(4\mid m-2\).

Ren et al.\ \cite[Theorem~3.1 and Example~3.2(2)]{Ren}
determined the dimension \(4m+3\), the lower bound
\(d(D_m)\ge (2^{m-1}-2)/15+2^{m-4}\) and the parameters
\([63,27,12]\) at \(m=6\). At this exceptional length, \(189\)
of the \(315\) minimum words are nonconstant on all three cosets
of the cubes (Theorem~\ref{th:six}). At \(m=10\) the bound is
\(98\) and the exact distance is \(302\). In general the relative
distance tends to \(1/3\), with leading correction \(-4/(3s)\).

The frequency set of a Schur product of cyclic codes is the sumset
of the two frequency sets \cite{Cascudo,Ren}.
After a multiplier permutation each word restricts to
\(\Tr_{K/\F_2}(a_jx+b_j/x)+c_j\) on the \(j\)-th coset of the
cubes, with \(\sum_j a_j=\sum_j b_j=0\)
(Section~\ref{sec:trace}). If just two restrictions are nonconstant,
their coefficient pairs coincide. When \(a_jb_j\ne0\), scaling by \(a_j\)
reduces both character sums to partial Kloosterman sums with
the same parameter \(t=a_jb_j\).

Index the coordinates by \(K^\times\), with permutations acting by
\((g\cdot c)(x)=c(g^{-1}x)\). Let \(\ncycle\) be the group of
multiplications by elements of \(K^\times\) and
\(\Di=\langle\ncycle,x\mapsto x^{-1}\rangle\).
A cyclic code is reversible if it is invariant under inversion. Put
\[
 \low=\{c\in D_m\mid 0<\wt(c)<N-s\},\qquad
 \edge=\{c\in D_m\mid\wt(c)=N-s\}.
\]
Let \(\Efull\) denote the set of \(K\)-isomorphism classes of ordinary
elliptic curves \(E/K\) with \(E[3]\subset E(K)\). Write
\(\tau_E=Q+1-\#E(K)\), and put
\(\EE_3^{>s}(K)=\{[E]\in\Efull\mid\tau_E>s\}\).

\begin{theorem}[Low weights and the endpoint]\label{th:main}
For \(m\ge10\) there are bijections
\begin{align}
 \low/\ncycle&\ \longleftrightarrow\ \EE_3^{>s}(K),
 &\wt(c)&=N-\frac{2s+\tau_E}{3},
 \label{eq:mainopen}\\
 \edge/\Di&\ \longleftrightarrow\ \Efull.
 \label{eq:mainedge}
\end{align}
Each cyclic orbit in \eqref{eq:mainopen} has length \(n\) and is stable
under inversion. Each dihedral orbit in \eqref{eq:mainedge} consists of two
cyclic orbits of length \(n\) interchanged by inversion. Both
correspondences commute with the action of squaring on coordinates
and on curve coefficients.

For \(m=6\), \eqref{eq:mainedge} still holds. In \eqref{eq:mainopen}
one must first remove three cyclic orbits of weight \(12\), described
in Theorem~\ref{th:six}.
\end{theorem}

Of the three partial Kloosterman sums, two are equal. Using these
two gives \eqref{eq:mainopen}. Pairing either with the third cancels
the trace contribution and gives \eqref{eq:mainedge}.

For a negative quadratic discriminant \(D\) let \(h(D)\) be the proper
ideal class number of the order of discriminant \(D\). We use the
unweighted convention
\begin{equation}\label{eq:H}
 \Hh(D)=\sum_{\substack{f\ge1,\ f^2\mid D\\D/f^2\equiv0,1\pmod4}}
                h(D/f^2).
\end{equation}
For \(r_m=m\bmod3\) in \(\{0,1,2\}\), put
\begin{equation}\label{eq:extreme}
 e_m=5+6r_m,\qquad
 \ts=2s-e_m,\quad \ds=\frac{\ts^2-4Q}{9}.
\end{equation}
Denote by \(A_w\) the number of words of weight \(w\) in \(D_m\).

\begin{theorem}[Distance and multiplicities]\label{th:weights}
For every \(m\) in \eqref{eq:notation},
\begin{align}
 d=d(D_m)&=\frac{(s-2)^2}{3}+2r_m,\label{eq:min}\\
 A_d&=n\Hh(\ds)+189\,\one_{\{m=6\}},\label{eq:adm}\\
 A_{N-s}&=\frac{n(Q-4)}{6}.\label{eq:boundary}
\end{align}
The weights in \(0<w<N-s\) are precisely
\[
 w_\ell=d+6\ell,\qquad
 \tau_\ell=\ts-18\ell>s,\qquad \ell\in\Z_{\ge0}.
\]
For every such \(\ell\),
\begin{equation}\label{eq:tail}
 A_{w_\ell}=n\Hh\bigl((\tau_\ell^2-4Q)/9\bigr)
       +189\,\one_{\{m=6,\ \ell=0\}}.
\end{equation}
\end{theorem}

Full rational \(3\)-torsion means that \((\pi-1)/3\) is an
endomorphism, where \(\pi\) denotes Frobenius. Adjoining this
element to \(\Z[\pi]\) divides the discriminant by nine, accounting
for the denominator in \eqref{eq:tail}. At \(m=22\) this condition selects \(110\)
of the \(374\) classes of trace \(4085\) (Example~\ref{ex:22}).

\subsection{Orbit lengths and minimum supports}
Equivalence means membership in the same \(\autd\)-orbit.
Write \(\Pic(R)\) for the invertible ideal class group of an order
\(R\). A torsor is a nonempty set with a free transitive group action.

\begin{theorem}[Permutation equivalence]\label{th:equiv}
The permutation automorphism group is
\begin{equation}\label{eq:group}
 \G=\autd=
 \{x\mapsto\lambda x^{\sigma 2^i}\mid
 \lambda\in K^\times,\ \sigma=\pm1,\ 0\le i<m\}.
\end{equation}
Suppose \(m\ge10\). Two words of the same weight in
\(\low\cup\edge\) are equivalent if and only if their curve
classes in Theorem~\ref{th:main} are conjugate under
\(\operatorname{Gal}(K/\F_2)\).
The minimum words form \(\Hh(\ds)/m\) orbits of
length \(mn\). Fix a root \(\pi\) of \(X^2-\ts X+Q\).
For each order \(R\) in \(\Q(\pi)\) containing \(\Z[(\pi-1)/3]\),
the \(\G\)-orbits of minimum words whose curves have endomorphism
ring \(R\) form a torsor under
\[
 \Pic(R)/\langle[\pp]\rangle,\qquad \pp=(2,\pi)R,
 \qquad \ord_{\Pic(R)}[\pp]=m.
\]
\par
For \(m=6\) the minimum words form two orbits of lengths \(126\) and \(189\).
\end{theorem}

\begin{theorem}[Short orbits]\label{th:short}
Let \(m\ge10\). The second positive weight is \(d+6\). All its
\(\G\)-orbits have length \(mn\), except when \(m=18\). In that case
there are three orbits of length \(18n\), one of length \(6n\) and
one of length \(3n\).

More generally, a \(\G\)-orbit of length less than \(mn\) at
weight \(w_\ell<N-s\) implies \(m\le60(e_m+18\ell)\).
\end{theorem}

Section~\ref{sec:endpoint} counts orbits of each length, both for a
given trace and for all words of weight \(N-s\).

Let \(\Min\) be the family of supports of minimum-weight words
and \(\Dmin\) the binary span of their incidence vectors.
Write \(\Part\) for the partition of \(K^\times\) into cosets of the
cubes and \(B(\Part)\) for the space of binary functions constant
on each part.

\begin{theorem}[Reconstruction]\label{th:recover}
The family \(\Min\), regarded as a collection of subsets of the
coordinate set, determines \(\Part\) without field labels or a cyclic
ordering. We have
\begin{equation}\label{eq:recover}
 D_m=\Dmin+B(\Part),\quad
 \Aut(\Min)=\Aut_{\mathrm{perm}}(\Dmin)=\G .
\end{equation}
Here \(\Aut(\Min)\) consists of coordinate permutations preserving \(\Min\).

For the fixed shift group \(\ncycle\), the number of binary cyclic
codes of dimension \(4m+3\) containing \(\Dmin\) is one if \(3\nmid m\)
and three if \(3\mid m\). All have minimum distance \(d\) and
minimum support family \(\Min\). Only \(D_m\) is reversible.
If \(3\mid m\), inversion interchanges the other two codes.
In particular \(D_m\) is the unique \(\Aut(\Min)\)-invariant binary
linear code of dimension \(4m+3\) containing \(\Dmin\).
\end{theorem}

For \(m\ge10\) the reconstruction uses only linear algebra and
coordinatewise products. Writing \(\Stab(U)=\{b\in\F_2^n:b\star U\subseteq U\}\)
for the multiplicative stabilizer of a code \(U\), we obtain
\[
             D_m=\Dmin+\Stab\bigl((\Dmin)^{\star 2}\bigr).
\]
Among the cyclic codes in Theorem~\ref{th:recover}, \(D_m\) alone
then has the smallest Schur square dimension
(Theorem~\ref{th:square} and Corollary~\ref{cor:square}).
Without cyclicity, an inequivalent code with the same parameters
and minimum supports exists for every \(m\ge10\)
(Section~\ref{sec:reconstruct}).

The commutator subgroup \(\Gamma_0\) of \(\Aut(\Min)\) equals
\(\ncycle\). Thus the minimum supports also determine the group
of translations. For any support \(S\), form the binary Gram matrix
\[
 B_S=\bigl(|gS\cap hS|\bmod 2\bigr)_{g,h\in\Gamma_0}.
\]

\begin{theorem}[Recovery of the curve parameter]\label{th:Gram}
Let \(m\ge10\) and \(S=\supp(c)\) for \(c\in\low\cup\edge\).
Apart from \(X\) and \(X+1\), the characteristic polynomial
of \(B_S\) over \(\F_2\) has just one distinct monic irreducible
factor \(M_S\). It is the minimal polynomial over \(\F_2\) of
the unique \(t\in K\) satisfying \(j(E)=t^{-2}\), where \([E]\)
corresponds to \(c\) in Theorem~\ref{th:main}.
Two such supports \(S,T\) of equal size are
equivalent if and only if \(M_S=M_T\).
\end{theorem}

For \(m\ge10\), one row of \(B_S\), indexed by relative
translations, determines the cyclic orbit in \(\low\) or the
dihedral orbit in \(\edge\)
(Proposition~\ref{prop:row}). The polynomial \(M_S\) also determines
how many quotients by lines in \(E[3]\) retain full rational
\(3\)-torsion (Theorem~\ref{th:cubes}).

\subsection{Related work}
For the dual Melas code, elliptic curves and class numbers enter
the weight distribution through binary Kloosterman sums \cite{LW,SV}.
Li, Li and Sun \cite{LLS}
adjoin coset indicators to this code for a subgroup of index
\((4^r-1)/3\) over \(\F_{4^{2r}}\). In \(D_m\) the three cosets carry
separate trace functions linked by two zero-sum constraints. The
resulting weight calculation involves a Kloosterman sum and its
cubic twist. We give their joint distribution in Section~\ref{sec:joint}.

Schoof \cite[Theorem~4.9(ii)]{Schoof} counts curves of prescribed
trace with full rational torsion. Waterhouse's ideal class action
\cite{Waterhouse} gives the orbit lengths. Lison\v{e}k and Moisio
\cite{LM} study subfield descent for \(\Kl(t)=-1\) in our notation.
In characteristic greater than three, Moisio \cite{Moisio} uses
Dickson polynomials and primitive divisors. For traces near the
Hasse bound we factor the defect in prime-degree extensions and
apply the primitive divisor theorem of Bilu, Hanrot and Voutier
\cite{BHV} to Lucas and Lehmer sequences.

\section{The three cosets and the coefficient constraints}\label{sec:trace}

The \emph{blocks} \(H_j=\gamma^j(K^\times)^3\), \(j\in\Z/3\Z\),
each have size \(N\). Write \(\Tr=\Tr_{K/\F_2}\) and \(\psi(z)=(-1)^{\Tr(z)}\).

\begin{lemma}\label{lem:frequency}
After the common multiplier permutation \(f(x)\mapsto f(x^{40})\), the frequency
sets of the two factors in \eqref{eq:code} are
\[
 I_1=\{N,-N\},\qquad I_2=I_1\cup Q_1\cup Q_{-1}.
\]
\end{lemma}
\begin{proof}
Write a word over \(K\) as \(\sum_{i\bmod n}b_ix^i\) on
\(K^\times\). Its frequencies are the indices with \(b_i\ne0\).
A defining zero \(\gamma^j\) imposes
\(\sum_{x\in K^\times}x^j\sum_i b_i x^i=n b_{-j}=0\).
Thus the excluded frequencies form \(-T(\delta)=T(\delta)\). The two largest distinct values of
\(\min\{|j|:j\bmod n\in Q_i\}\) as \(i\) varies are
\(\delta_1,\delta_2\) \cite{Huang}. Thus the complements of the defining sets are
\(\{\pm N\}\) and \(\{\pm N\}\cup Q_{\delta_2}\cup Q_{-\delta_2}\),
respectively \cite[Lemma~2.1 and \S3]{Ren}. Since
\(40\delta_2=7n-1\) and \(40N\equiv N\pmod n\), multiplication
by \(40\) permutes the residues and gives the stated sets.
\end{proof}

This multiplier normalizes \(\ncycle\) and commutes with inversion
and squaring. Hence it preserves the orbit questions in
Section~\ref{sec:intro}. We use the resulting coordinates throughout.
In a binary word coefficients along a doubling orbit are successive
squares, so the disjoint orbits \(Q_{\pm1}\) of size \(m\) give
\[
 V=\{(\Tr(ax+b/x))_{x\in K^\times}\mid a,b\in K\}.
\]
As \(x^N\) runs through \(\F_4^\times\), the functions
\(\Tr_{\F_4/\F_2}(c x^N)\), \(c\in\F_4\), give the lift
\(\widetilde{\mathcal B}\) of the length-three even-weight code
\(\mathcal B\) to functions constant on each block.

\begin{proposition}[Block representation]\label{prop:block}
The words of \(D_m\) are exactly the functions
\begin{equation}\label{eq:block}
 c(x)=c_j+\Tr(a_jx+b_j/x)\quad (x\in H_j),
 \qquad c_j\in\F_2,\quad a_j,b_j\in K,
\end{equation}
with
\begin{equation}\label{eq:coupling}
 a_0+a_1+a_2=b_0+b_1+b_2=0.
\end{equation}
The three constants can be chosen independently. All the parameters
are unique, and \(\dim D_m=4m+3\).
\end{proposition}
\begin{proof}
The code is \(\widetilde{\mathcal B}\star(\widetilde{\mathcal B}+V)\).
Products of pairs of distinct nonzero words of \(\mathcal B\) give all
three unit vectors. Also, multiplying the lifts of \((1,0,1)\)
and \((0,1,1)\) by two independently chosen words in \(V\) and
adding gives the pairs
\((a_0,b_0),(a_1,b_1),(a_0+a_1,b_0+b_1)\).
This proves both inclusions.

On \(H_j\) the monomials in the expansion have exponents
\(0,\pm2^i\), \(0\le i<m\), distinct modulo \(N\).
Indeed a collision between nonzero exponents would imply
\(2^r\equiv\pm1\bmod N\) for some \(1\le r<m\), or \(N\mid2\).
For \(r\le m-2\) this contradicts \(2^r+1<N\), and for
\(r=m-1\) multiplication by two gives \(1\equiv\pm2\bmod N\).
The monomials are therefore independent on each block, as
translating to \(H_0\) gives distinct characters of that group.
Thus the restriction determines \(c_j,a_j,b_j\) uniquely.
There are four free field elements and three free bits.
\end{proof}

Call a block \emph{active} if the restriction is nonconstant,
equivalently if \((a_j,b_j)\ne(0,0)\). By \eqref{eq:coupling}
there are zero, two or three active blocks. In the two-block case
the nonzero coefficient pairs coincide.

\section{Partial Kloosterman sums}\label{sec:sums}
For \(t\in K\) define
\[
 S_j(t)=\sum_{x\in H_j}\psi(x+t/x),\qquad
 \Kl(t)=\sum_{x\in K^\times}\psi(x+t/x).
\]
For \(a\in H_i\), the substitution \(y=ax\) gives the character
sum \(S_{i+j}(ab)\) on \(H_j\). For \(a=0\), \(b\ne0\), use
\(y=b/x\) and \(t=0\). An active block with sum \(S\) contributes
\begin{equation}\label{eq:localwt}
 \frac{N-(-1)^{c_j}S}{2}
\end{equation}
to the weight. Since \(N\) is odd, so is \(S\). The minimizing
constant is unique.

\subsection{A twisted sum}
For \(t\in H_r\), the involution \(x\mapsto t/x\) sends \(H_j\)
to \(H_{r-j}\). Write \(A(t)=S_{2r}(t)\) for the sum on the fixed
block, \(B(t)\) for the common sum on the other two and
\(L(t)=A(t)-B(t)\). Thus
\begin{equation}\label{eq:AB}
 A=\frac{\Kl+2L}{3},\qquad B=\frac{\Kl-L}{3}.
\end{equation}

\begin{lemma}[Cubic sum identity]\label{lem:DI}
For \(t\in K^\times\),
\begin{equation}\label{eq:DI}
 L(t)=\sum_{z\in K}\psi(z^3/t+z).
\end{equation}
\end{lemma}
\begin{proof}
Let \(\chi\) have order three. Grouping the twisted sum by cosets gives
\(A-B=\sum_{x\ne0}\chi(tx)\psi(x+t/x)\). Thus \eqref{eq:DI} is the
Duke--Iwaniec identity \cite[(2)]{DI} at \(1/t\). In characteristic
two we can also prove it by counting roots.

For \(v\in K\), let \(h,h_0\) count the distinct roots of
\(X^2+vX+t^3=0\) in \(K,H_0\), respectively. Let \(r\) count
the distinct roots of \(Z^3+tZ=v\) in \(K\). Then
\begin{equation}\label{eq:fibercount}
                       3h_0-h=2r-2.
\end{equation}
At \(v=0\) the counts are \((1,1,2)\). Otherwise choose a root
\(x\in\overline K\) of the quadratic. The three cubic roots
\(w+t/w\), \(w^3=x\), are
distinct since a collision forces \(x^2=t^3\). Since \(w\) and \(t/w\) are the two roots of
\(W^2+(w+t/w)W+t\), their sum lies in \(K\) precisely when
\(w^Q=w\) or \(w^Q=t/w\). If \(x\in K\) the latter is impossible,
giving \((2,2,3)\) or \((2,0,0)\) according as \(x\) is a cube or not.
Otherwise \(x^{Q+1}=t^3\), so \(x^{(Q^2-1)/3}=1\). Of the three
cube roots in \(\F_{Q^2}\) exactly one has norm \(t\), since the
norm squares the cube roots of unity. This gives \((0,0,1)\).
Summing \eqref{eq:fibercount} against \(\psi(v/t)\) gives
\(3A-\Kl=2L\) on the left by \(X=tx\), and twice the sum in
\eqref{eq:DI} on the right by orthogonality.
\end{proof}

\subsection{The large values of the cubic sum}
For related cubic sums see \cite[Theorem~5 and Lemma~21]{CHZ}.

\begin{proposition}\label{prop:L}
For \(t\ne0\), one has \(L(t)\in\{0,\pm2s\}\) if \(t\in H_0\)
and \(L(t)\in\{\pm s\}\) otherwise. Moreover, \(\abs{L(t)}=2s\)
exactly when \(t=(u^4+u)^3\) for some \(u\in K\setminus\F_4\).
For every such \(u\) one has \(L(t)=2s\psi(u^3)\).
\end{proposition}
\begin{proof}
The radical of the polar form of \(z\mapsto\Tr(z^3/t)\) is
given by \((v/t)^{Q/2}+v^2/t=0\), since the polar form at
\(v,z\) is \(\Tr((v^2z+vz^2)/t)\). Squaring gives \(v=0\)
or \(v^3=t\), so the radical has dimension zero for a noncube
and two for a cube. For a binary quadratic
function \(q\) vanishing at zero with polar radical \(R\),
orthogonality after the substitution \(z'=z+v\) gives
\[
 \left(\sum_z(-1)^{q(z)}\right)^2
     = Q\sum_{v\in R}(-1)^{q(v)}.
\]
The restriction to \(R\) is linear, proving the assertion on
magnitudes by \eqref{eq:DI}.

If \(t=a^3\), substitute \(z=ay\) to obtain
\(L(t)=C(a)=\sum_y\psi(y^3+ay)\). The radical is now \(\F_4\).
On it \(\Tr(y^3)=0\), because \(y^3\in\F_2\) and \(m\) is even.
Thus the nonzero values occur exactly when
\(\Tr_{K/\F_4}(a)=0\). This hyperplane is the image of the
\(\F_4\)-linear map \(u\mapsto u^4+u\), by telescoping and a
dimension count. For \(a=u^4+u\), translation by \(u^2\)
cancels the linear part under the trace and gives
\(C(a)=\psi(u^3)C(0)\).

The curve \(Y^2+Y=X^3\) has nine points over \(\F_4\), so both
Frobenius roots over \(\F_4\) are \(-2\). As \(m/2\) is odd,
its number of points over \(K\) is \(Q+1+2s\). Counting the same
points by the \(X\)-coordinate gives \(C(0)=2s\), as claimed.
\end{proof}

\begin{corollary}\label{cor:blockbound}
For every \(t\in K\) and every \(j\) one has \(\abs{S_j(t)}\le2s<N\).
\end{corollary}
\begin{proof}
For \(t\ne0\), Hasse's bound gives \(\abs{\Kl(t)}\le2s\)
by the elementary point count \eqref{eq:countE} below.
Apply \eqref{eq:AB} and Proposition~\ref{prop:L}.
For \(t=0\), squaring exchanges \(H_1,H_2\), so \(G_j=S_j(0)\)
satisfy \(G_1=G_2\). From \(1+3G_0=C(0)\) and
\(G_0+2G_1=-1\) we obtain
\begin{equation}\label{eq:G}
 G_0=(2s-1)/3,\qquad G_1=G_2=-(s+1)/3.
\end{equation}
Finally \(s\ge8\) gives \(N>2s\).
\end{proof}

\section{Rational three-torsion and the choice of twist}\label{sec:curves}

\subsection{The ordinary model}
Consider
\begin{equation}\label{eq:E}
 E_{t,b}\colon\quad Y^2+XY=X^3+bX^2+t^2,\qquad
 t\in K^\times,\quad b\in K.
\end{equation}
Every ordinary elliptic curve over \(K\) has this form. Its
Weierstrass coefficient \(a_1\) is nonzero, so we can scale it
to one and translate \(X,Y\) successively to kill \(a_3,a_4\).
The remaining constant is a square since \(K\) is perfect.
The discriminant is \(t^2\ne0\) and \(j=t^{-2}\).
For fixed \(t\) the two \(K\)-isomorphism classes are distinguished
by \(\Tr(b)\). Indeed, in the change \(X=v^2X'+r,\,
Y=v^3Y'+v^2lX'+z\), comparing the \(X'Y',Y',X'\) coefficients
gives \(v=1,r=z=0\), leaving \(b\mapsto b+l^2+l\).
For \(X\ne0\), the equation for \(Y/X\) has
\(1+\psi(X+b+t^2/X^2)\) solutions. There is one point above
\(X=0\) and one at infinity. Since \(\Tr(v^2)=\Tr(v)\),
\begin{equation}\label{eq:countE}
 \#E_{t,b}(K)=Q+1+\psi(b)\Kl(t).
\end{equation}
In particular the Frobenius trace is \(-\psi(b)\Kl(t)\).
Over any binary field of cardinality \(Q\ge4\),
\begin{equation}\label{eq:mod4}
 \Kl(t)\equiv-1\pmod4\qquad(t\ne0).
\end{equation}
Indeed \(x\mapsto t/x\) has a unique fixed point contributing \(1\).
The remaining \((Q-2)/2\) pairs each contribute \(2\bmod4\),
and their number is odd.

\begin{theorem}[Torsion criterion]\label{th:torsion}
The curve \(E_{t,b}\) has full rational \(3\)-torsion if and only if
there exists \(u\in K\setminus\F_4\) with
\begin{equation}\label{eq:parameter}
 t=(u^4+u)^3,\qquad \Tr(b)=\Tr(u^3).
\end{equation}
Equivalently, \(L(t)=2s\psi(b)\).
\end{theorem}
\begin{proof}
Let \(P=(X,Y)\) with \(X\ne0\). The tangent has slope \(X+Y/X\),
so the duplication formula gives
\(x(2P)=(X+Y/X)^2+(X+Y/X)+b=X^2+t^2/X^2\).
The condition \(x(2P)=X\) forces \(2P=-P\), since \(2P=P\)
would give the identity. Thus the four abscissas of the nonzero
points in \(E_{t,b}[3]\) are the roots of
\begin{equation}\label{eq:division}
 X^4+X^3+t^2=0.
\end{equation}
They are distinct and nonzero, as the derivative is \(X^2\).

Suppose all four abscissas lie in \(K\). Their reciprocals solve
\(t^2z^4+z+1=0\). The difference \(d\) of two distinct solutions
satisfies \(d^3=t^{-2}\). Hence \(t\) is a cube. Write \(t=a^3\).
The reciprocal roots form \(z_0+a^{-2}\F_4\). Writing
\(z_0=u^2/a^2\) and substituting gives \(a^2=u^8+u^2\), so
\(a=u^4+u\) and \(u\notin\F_4\). Conversely such an \(a\) gives
the four distinct abscissas
\begin{equation}\label{eq:abscissas}
 X_c=\left(\frac{a}{u+c}\right)^2,\qquad c\in\F_4 .
\end{equation}

For the ordinates put \(w=u+c\), so \(a=w^4+w\). We obtain
\begin{align*}
 \Tr(X_c+b+t^2/X_c^2)
 &=\Tr(a/w+b+aw^2)\\
 &=\Tr(b+1+w^3)=\Tr(b+u^3).
\end{align*}
Here \(\Tr(w^6)=\Tr(w^3)\), \(\Tr(1)=0\), and
\(\Tr(cu^2)=\Tr(c^2u)\) for \(c\in\F_4\), while \(c^3\in\F_2\).
All four tests therefore have the same answer. This proves
\eqref{eq:parameter}. The last assertion follows from
Proposition~\ref{prop:L}.
\end{proof}

\subsection{Removing the marking}
Let \(\X=\{t\in K^\times\mid \abs{L(t)}=2s\}\). Define
\[
 \eps(t)=L(t)/(2s),\qquad \tau(t)=-\eps(t)\Kl(t)
 \quad(t\in\X).
\]
By Theorem~\ref{th:torsion}, each \(t\in\X\) selects a unique
class \([E_t]\in\Efull\) of trace \(\tau(t)\). Since \(j=t^{-2}\)
recovers \(t\), this gives a bijection
\begin{equation}\label{eq:tbij}
 \X\ \xrightarrow{\ \sim\ }\ \Efull,\qquad t\mapsto[E_t].
\end{equation}

\begin{proposition}\label{prop:fiber}
The fiber of \(u\mapsto(u^4+u)^3\) through \(u\notin\F_4\)
consists of the twelve elements \(\lambda u+c\),
\(\lambda\in\F_4^\times,\ c\in\F_4\). Moreover,
\[
 \X\simeq\mathbb P_{\F_4}(\ker\Tr_{K/\F_4}),
 \qquad \#\X=(Q-4)/12 .
\]
\end{proposition}
\begin{proof}
Two preimages \(u,v\) give the same parameter precisely when
\(v^4+v=\lambda(u^4+u)\), or \(v-\lambda u\in\F_4\), for some
\(\lambda\in\F_4^\times\). The twelve choices are distinct since
\(u\notin\F_4\). By Proposition~\ref{prop:L}, sending a line
\(a\F_4\) in the trace kernel to \(a^3\) gives the stated bijection.
\end{proof}

In \eqref{eq:abscissas}, replacing \(u\) by \(\lambda u+c\)
permutes the indices by \(d\mapsto(c+d)/\lambda\).
These permutations form \(A_4\), since nontrivial translations
are double transpositions and nontrivial scalings are three-cycles.
Fix one preimage and label the four abscissas by the corresponding
lines \([P],[R],[P+R],[P-R]\) for a basis \((P,R)\) of \(E_t[3]\).
Changes of basis preserving the Weil pairing act on the lines through
\(\mathrm{SL}_2(\F_3)/\{\pm I\}\simeq A_4\). With this initial labeling
the fiber therefore corresponds bijectively to ordered bases with
pairing \(e_3(P,R)\), modulo simultaneous negation.

\subsection{Counting by endomorphism ring}
Define
\begin{align}
 \A&=\{\tau\in\Z\mid \tau\text{ odd},\ \abs{\tau}<2s,\
                              \tau\equiv Q+1\pmod9\},\label{eq:allowed}\\
 \X_\tau&=\{t\in\X\mid \tau(t)=\tau\},\qquad
 \deltat=(\tau^2-4Q)/9\quad(\tau\in\A).\nonumber
\end{align}
Every \([E]\in\Efull\) has trace in \(\A\) by ordinarity,
Hasse's bound and divisibility of its group order by nine.

\begin{proposition}[Full torsion count]\label{prop:class}
For \(\tau\in\A\) let \(\pi\) be a root of \(X^2-\tau X+Q\) and
let \(\mathbb L=\Q(\pi)\). Then \(\X_\tau\) has \(\Hh(\deltat)\) elements.
The possible endomorphism rings in this set are precisely the orders
\[
 \Z[(\pi-1)/3]\subseteq R\subseteq\OO_{\mathbb L}.
\]
Each such \(R\) contributes \(h(\disc R)\) elements. In particular
every trace in \(\A\) occurs.
\end{proposition}
\begin{proof}
By Waterhouse \cite[Theorems~4.1, 4.2 and 4.5]{Waterhouse}, each
odd \(\tau\) with \(\abs\tau<2s\) determines one ordinary
isogeny class over \(K\). Identify its
rational endomorphism algebra with \(\mathbb L\) by sending the \(Q\)-power
Frobenius to \(\pi\). Every order containing \(\Z[\pi]\) occurs,
and for each such order the classes with that ring form a torsor
under \(\Pic(R)\). The discriminant \(\tau^2-4Q\) is odd, so all
these orders are maximal at the characteristic.

Full rational \(3\)-torsion is equivalent to \(\pi-1\) killing
\(E[3]\). Since multiplication by \(3\) is separable, this is
equivalent to a factorization of \(\pi-1\) through \([3]\).
The factor is defined over \(K\) by uniqueness. Thus, for each
curve separately, the precise condition is
\begin{equation}\label{eq:ring}
 \beta=(\pi-1)/3\in\End_K(E).
\end{equation}
Its field trace and norm are \((\tau-2)/3\) and \((Q+1-\tau)/9\),
respectively. Both are integers by \eqref{eq:allowed} and
\(Q\equiv1\bmod3\). Hence \(\Z[\beta]\) is an order. It contains
\(\Z[\pi]\) with index three and has discriminant \(\deltat\).
Writing \(\Z[\beta]=\Z+c\OO_{\mathbb L}\), its overorders have the form
\(\Z+(c/f)\OO_{\mathbb L}\) for \(f\mid c\), with discriminants
\(\deltat/f^2\). Their class numbers sum to \(\Hh(\deltat)\) by
\eqref{eq:H}. Apply the bijection \eqref{eq:tbij}.
\end{proof}

Summing over the traces and using Proposition~\ref{prop:fiber} gives
\begin{equation}\label{eq:mass}
 \sum_{\tau\in\A}\Hh(\deltat)=\frac{Q-4}{12}.
\end{equation}
The entire isogeny class has size \(\Hh(9\deltat)\).
Divisibility of the group order by nine ensures the existence of
a representative satisfying \eqref{eq:ring}, but individual curves
may have cyclic \(3\)-primary torsion.

\section{The low-weight spectrum}\label{sec:low}

\begin{lemma}[Simultaneous bias]\label{lem:bias}
Suppose a word has exactly two active blocks. Let \((a,b)\) be
their common coefficient pair and \(S,S'\) their character sums. If \(ab\notin\X\), then
\[
 (|S|+|S'|)/2<s.
\]
If \(t=ab\in\X_\tau\), then \(a,b\ne0\), the fixed block in the
variable \(y=ax\) is \(H_0\), and
\begin{equation}\label{eq:twosums}
 A(t)=\eps(t)\frac{4s-\tau}{3},\qquad
 B(t)=-\eps(t)\frac{2s+\tau}{3},\qquad
 \eps(t)\equiv\tau\pmod4 .
\end{equation}
Maximizing \(N-\wt(c)\) over the three constants gives \(s\)
for one fixed and one repeated block, and \((2s+\tau)/3\)
for the two repeated blocks.
\end{lemma}
\begin{proof}
For \(ab=0\) use \eqref{eq:G}. Otherwise put \(t=ab\),
\(\kappa=\Kl(t)\), \(\lambda=L(t)\). If \(t\notin\X\), then \(\abs \lambda\le s\) and
\(\abs \kappa<2s\), the latter being strict by \eqref{eq:mod4}.
For two repeated blocks \(\abs B=\abs{\kappa-\lambda}/3<s\).
For the mixed pair use
\[
 |A|+|B|=\max\{|A+B|,|A-B|\}
        =\max\{|2\kappa+\lambda|/3,|\lambda|\}<2s .
\]
For \(t\in\X\) we have \(t\in H_0\). Substitute \(\kappa=-\eps(t)\tau\) and
\(\lambda=2s\eps(t)\) in \eqref{eq:AB} and use \eqref{eq:mod4}.
Now \(A,B\) have opposite signs. Setting the inactive block to
zero and choosing the minimizing constants in \eqref{eq:localwt}
gives the maximum deficit \((|S|+|S'|)/2\).
\end{proof}

For \(t\in\X\) let \(c_B(t),c_A(t)\) be the bits determined by
\[
 (-1)^{c_B(t)}=-\eps(t),\qquad c_A(t)=1+c_B(t)\quad\text{in }\F_2 .
\]
Put \(p_t(y)=\Tr(y+t/y)\) for \(y\ne0\). With \(y=ax\),
\(a\in K^\times\) and \(j\in\{1,2\}\), define
\begin{align}
 f_{t,a}(x)
   &=\one_{\{y\notin H_0\}}\bigl(c_B(t)+p_t(y)\bigr),\label{eq:f}\\
 g_{t,a,j}(x)
   &=\one_{\{y\in H_0\}}\bigl(c_A(t)+p_t(y)\bigr)
      +\one_{\{y\in H_j\}}\bigl(c_B(t)+p_t(y)\bigr).
      \label{eq:g}
\end{align}

\begin{proposition}[Words on two active blocks]\label{prop:words}
Among words with exactly two active blocks the following lists
are exhaustive and contain no repetitions.
\begin{enumerate}
\item The words in \(\low\) are \(f_{t,a}\) for \(t\in\X\) with
\(\tau(t)>s\) and \(a\in K^\times\). Both active blocks have
weight \(\bigl(N-(2s+\tau(t))/3\bigr)/2\).
\item The words in \(\edge\) are \(g_{t,a,j}\) for \(t\in\X\),
\(a\in K^\times\) and \(j\in\{1,2\}\).
\end{enumerate}
\end{proposition}
\begin{proof}
The inactive block is zero, since otherwise it contributes \(N\).
By \eqref{eq:coupling} and Lemma~\ref{lem:bias} the common pair
satisfies \(t=ab\in\X\).
On a mixed pair the deficit \(s\) requires the unique minimizing
constant on each block. On a repeated pair different constants
give weight \(N\), and taking both unfavorable constants gives
weight greater than \(N\). The remaining choice gives
\(N-(2s+\tau(t))/3\), which cannot equal \(N-s\) since
\(\tau(t)\) is odd and \(s\) is even. This proves necessity.

Conversely both formulas use the same pair \((a,t/a)\) twice and
zero once, so they define words of \(D_m\) with the indicated weights.
The block representation recovers \(a,t/a\), hence \(t\), and
the active indices recover \(j\) in \eqref{eq:g}.
\end{proof}

\begin{proof}[Proof of Theorem~\ref{th:main} for \(m\ge10\)]
If all blocks are constant, any nonzero word has weight at least
\(N\). If all three are active, Corollary~\ref{cor:blockbound}
gives weight at least \(3(N-2s)/2>N\), since \(s\ge32\) gives \(N>6s\).
Thus Proposition~\ref{prop:words} covers the entire range.
The action on the parameters of \eqref{eq:f} and \eqref{eq:g}
is given below, with the last column omitted for \(f_{t,a}\).
\begin{equation}\label{eq:transport}
\begin{array}{c|ccc}
 \text{permutation}&t'&a'&j'\\ \hline
 x\mapsto\lambda x&t&a/\lambda&j\\
 x\mapsto1/x&t&t/a&-j\\
 x\mapsto x^2&t^2&a^2&-j
\end{array}
\end{equation}
Scaling acts freely. Since \(t\) is a cube, \(y\mapsto t/y\)
preserves \(p_t\) and exchanges the noncube cosets. The last row
uses \(\Tr(z^2)=\Tr(z)\). Squaring the coefficients in \eqref{eq:E}
preserves full rational \(3\)-torsion and sends \(t\) to \(t^2\).
The result follows from \eqref{eq:tbij}.
\end{proof}

\begin{proof}[Proof of Theorem~\ref{th:weights} for \(m\ge10\)]
Among odd traces in \eqref{eq:allowed}, the largest is \(2s-e\),
where \(e\) is the least positive odd integer congruent to
\(-(s-1)^2\bmod9\). For \(m\equiv2,6,10\bmod12\), respectively,
\(s\equiv2,8,5\bmod9\). Thus \(e=17,5,11\), respectively, as in
\eqref{eq:extreme}. In particular \(s>e_m\).
All traces above \(s\) are \(\ts-18\ell>s\), with
\(\ell\ge0\), and all occur by Proposition~\ref{prop:class}.
Their weights are
\[
 N-\frac{2s+\ts-18\ell}{3}
   =N-\frac{4s-e_m}{3}+6\ell
   =\frac{(s-2)^2}{3}+2r_m+6\ell.
\]
Each parameter contributes \(n\) words. The endpoint contributes
\(2n\#\X=n(Q-4)/6\), by Proposition~\ref{prop:fiber}.
\end{proof}

\begin{corollary}\label{cor:minwords}
For all admissible \(m\) the two-block minimum words are
\begin{equation}\label{eq:minwords}
 \one_{\{ax\notin H_0\}}\left(c_*+
       \Tr\left(ax+\frac{t}{ax}\right)\right),\qquad
 t\in\X_{\ts},\quad a\in K^\times ,
\end{equation}
where \(c_*=1\) for \(m\equiv10\bmod12\) and \(c_*=0\) otherwise.
For each prescribed inactive block there are \(N\Hh(\ds)\) such words.
\end{corollary}
\begin{proof}
The largest admissible trace at \(m=6\) is \(\ts=11>s=8\).
Proposition~\ref{prop:words} therefore gives the same two-block
minimum in this case. Section~\ref{sec:six} rules out a smaller
weight on three active blocks. Since \(\eps(t)\equiv-e_m\bmod4\) by
\eqref{eq:twosums}, the sign of \(B\) gives \(c_*\).
For \(a\in H_i\) the inactive block is \(H_{-i}\), leaving exactly
\(N\) choices of \(a\) for each \(t\).
\end{proof}

\section{The exceptional length 63}\label{sec:six}

Here \(s=8\), \(N=21\), and \(\A=\{11,-7\}\). The reduced forms
of discriminants \(-15,-23\) are \((1,1,4),(2,1,2)\) and
\((1,1,6),(2,\pm1,3)\), respectively. Thus the class numbers
are two and three. Put \(F=\F_8\) and
\(\mathcal R=\{r\in F\mid r^3+r^2+1=0\}\). We have
\begin{equation}\label{eq:F64}
 \X_{11}=\F_4\setminus\F_2,\qquad \X_{-7}=\mathcal R .
\end{equation}
Indeed squaring preserves \(\X_{11}\), which has two elements and
at most one fixed point, so these form the unique orbit of length two.
Each nonzero trace-zero element \(w\) of \(F\) satisfies \(w^3=w+1\),
and \(\Tr_{K/\F_4}(w)=\Tr_{F/\F_2}(w)=0\). Thus \(w^3=w+1\)
lies in \(\X\) and satisfies \(r^3+r^2+1=0\). The three such values
exhaust \(\X_{-7}\).

\begin{theorem}\label{th:six}
Every word with three active blocks has weight at least \(12\)
and none has weight \(13\). The words attaining \(12\) in this
case are parametrized uniquely as follows. Choose
\[
 j\in\Z/3\Z,\qquad r\in\mathcal R,\qquad a\in H_{-j}.
\]
Let \(x\) be the unique root of \(X^2+X=r^4\) in \(H_2\).
In cyclic order starting at \(j\), the coefficients are
\begin{align*}
 (a_j,a_{j+1},a_{j+2})&=a(1,x,1+x),\\
 (t_j,t_{j+1},t_{j+2})&=(r^4,r,r),\qquad
 b_i=t_i/a_i,\qquad c_i=0 .
\end{align*}
There are \(189\) such words, forming three cyclic orbits.
\end{theorem}
\begin{proof}
For \(t=0\) the largest absolute sum is five by \eqref{eq:G}. For \(0\ne t\notin\X\),
\(\abs{\Kl(t)}\le15\) and \(\abs{L(t)}\le8\) give
\(\abs A\le31/3\) and \(\abs B\le23/3\).
On \(\X_{11}\) and \(\X_{-7}\), respectively, the pairs
\((A,B)\) are \((-7,9)\) and \((13,-3)\).
Hence an active block has weight at least four, and weight five
is impossible since it would require \(\abs S=11\).
Three active blocks of weight \(12\) must all have weight four.
This requires \(t_i\in\mathcal R\), \(c_i=0\), and \(a_i\in H_{-i}\)
since the fixed block must be used three times.

Write \(p=t_j,\ q=t_{j+1},\ r'=t_{j+2}\) and \(x=a_{j+1}/a_j\).
Then \(a_{j+2}=a_j(1+x)\), and the second equation in
\eqref{eq:coupling} becomes \(p+q/x+r'/(1+x)=0\). Equivalently
\begin{equation}\label{eq:exception}
 x\in H_2,\quad 1+x\in H_1,\qquad
 px^2+(p+q+r')x+q=0 .
\end{equation}
If the three parameters coincide then \(x^2+x+1=0\), impossible
since \(\F_4^\times\subset H_0\). If they are distinct then
\(p+q+r'=1\) and \(pq=1/r'\). The inverse of a member of
\(\mathcal R\) satisfies \(X^3+X+1=0\), hence has trace zero in
\(F\). Thus \((px)^2+px=pq\) forces \(x\in F\), also impossible
since \(F^\times\subset H_0\).

Now choose \(j\) to be the unique position with the nonrepeated
parameter. Then \(q=r'=r\), and \(p\) is either \(r^2\) or \(r^4\).
The quadratic becomes \(x^2+x=r/p\). For \(p=r^2\) the right
side has trace zero in \(F\), again impossible. For \(p=r^4\)
it equals \(r^4\) and has trace one in \(F\). The two roots in
\(K\setminus F\) satisfy \(x^8=x+1\). Neither is a cube.
Indeed \(H_0=F^\times\F_4^\times\) by the group orders. If
\(x=v\omega\) with \(v\in F^\times,\ \omega\in\F_4^\times\),
then \(1=x+x^8=v(\omega+\omega^2)\). This forces
\(v=1,\ \omega\ne1\), so \(x^2+x=1\), a contradiction.
The eighth power interchanges \(H_1,H_2\), hence exactly one
root satisfies \eqref{eq:exception}.

Conversely these parameters satisfy both constraints and give weight
four on each block. The position of the nonrepeated parameter and
Proposition~\ref{prop:block} ensure uniqueness. For each \(r\), multiplication of the coordinates by \(\lambda\)
replaces \(a\) by \(a/\lambda\) and shifts \(j\) accordingly.
Thus all \(63\) choices of \(a\) form a single orbit. This gives three cyclic orbits and \(189\) words.
\end{proof}

\begin{proof}[Completion of Theorems~\ref{th:main} and~\ref{th:weights}]
By \eqref{eq:F64}, the only two-block words of weight below \(13\)
are the \(2\cdot63=126\) words of weight \(12\). The three-block
family brings the total to \(315\). At weight \(13\) only the mixed pairs in
\eqref{eq:g} occur, giving \(2\cdot63\cdot5=630\) words.
The actions in the proof of Theorem~\ref{th:main} apply unchanged
to these two-block words.
\end{proof}

\section{The joint distribution and the two-block enumerator}\label{sec:joint}

\begin{theorem}\label{th:joint}
Let \(M(\kappa,\lambda)=\#\{t\in K^\times\mid\Kl(t)=\kappa,\ L(t)=\lambda\}\).
For \(\kappa\equiv-1\bmod4\), \(\abs \kappa<2s\), put
\(H_\kappa=\Hh(\kappa^2-4Q)\).
If \(3\mid \kappa\), then \(M(\kappa,0)=H_\kappa\).
If \(3\nmid \kappa\), let \(\epsilon\in\{\pm1\}\) be determined by
\(\epsilon \kappa\equiv1\bmod3\), and define
\begin{equation}\label{eq:hk}
 h_\kappa=
 \begin{cases}
 \Hh\bigl((\kappa^2-4Q)/9\bigr),&9\mid Q+1+\epsilon \kappa,\\
 0,&\text{otherwise}.
 \end{cases}
\end{equation}
Then
\[
 M(\kappa,2s\epsilon)=h_\kappa,\qquad M(\kappa,-s\epsilon)=H_\kappa-h_\kappa.
\]
All other joint frequencies are zero.
\end{theorem}
\begin{proof}
By \eqref{eq:countE} and \eqref{eq:mod4}, trace \(-\kappa\)
forces \(\Tr(b)=0\), so each class has a unique representative
\(E_{t,0}\) with \(\Kl(t)=\kappa\). The ordinary count without the
torsion restriction gives \(H_\kappa\) parameters.

By \eqref{eq:AB}, \(L(t)\equiv\kappa\pmod3\). Since \(s\equiv-1\pmod3\),
this leaves only zero for \(3\mid\kappa\) and \(2s\epsilon,-s\epsilon\)
otherwise. The value \(2s\epsilon\) gives a full-torsion twist of
trace \(-\epsilon\kappa\). Conversely each such class has
\(\eps(t)=\epsilon\) by \eqref{eq:twosums} and \(\kappa\equiv-1\pmod4\),
so contributes to \(M(\kappa,2s\epsilon)\). Its count is
\eqref{eq:hk}, leaving \(H_\kappa-h_\kappa\) for the other value.
\end{proof}

\begin{corollary}\label{cor:marginal}
In order of increasing \(L=-2s,-s,0,s,2s\), the multiplicities
on \(K^\times\) are
\[
 \left(\frac{Q-2s}{24},\
       \frac{Q-s-2}{3},\
       \frac Q4,\
       \frac{Q+s}{3},\
       \frac{Q+2s-8}{24}\right).
\]
\end{corollary}
\begin{proof}
From \(C(0)=2s\), there are \((Q\pm2s)/2\) values of \(u\)
with \(\psi(u^3)=\pm1\). Remove the four elements of \(\F_4\)
from the positive count and divide both counts by twelve.
The zero count is \(N-\#\X=Q/4\), by Proposition~\ref{prop:L}.
For the two remaining counts, sum \(S_j(t)\) over \(t\in H_r\).
Changing the order of summation gives \(G_jG_{r-j}\).
It follows that
\[
 \sum_{t\ne0}L(t)
 =\sum_{r\bmod3}(G_{2r}^2-G_{2r+1}G_{2r-1})
 =(G_0-G_1)^2=s^2 .
\]
The two extreme values contribute \(s(s-2)/3\).
The remaining counts sum to \(2N\) and their difference
(positive minus negative) is \((2s+2)/3\).
\end{proof}

For odd \(v\) with \(\abs v\le N\), put
\[
 P_v(Z)=Z^{(N-v)/2}+Z^{(N+v)/2},\qquad
 F_Z(A,B)=2P_A(Z)P_B(Z)+P_B(Z)^2 .
\]
These polynomials record the independent choices of constants.

\begin{proposition}\label{prop:enumerator}
The weight enumerator \(W_2(Z)\) of words with exactly two active
blocks is given by
\begin{equation}\label{eq:enumerator}
 \frac{W_2(Z)}{n(1+Z^N)}
 =2F_Z(G_0,G_1)
 +\sum_{\kappa,\lambda}M(\kappa,\lambda)F_Z\left(\frac{\kappa+2\lambda}{3},\frac{\kappa-\lambda}{3}\right),
\end{equation}
where the sum runs over the pairs with \(M(\kappa,\lambda)>0\) in
Theorem~\ref{th:joint}.
\end{proposition}
\begin{proof}
For each \((a,b)\ne(0,0)\), the three choices of active blocks
give \(F_Z\) by \eqref{eq:localwt}, and the inactive block contributes
\(1+Z^N\). Each nonzero product \(ab\) occurs \(n\) times.
The \(2n\) pairs with zero product give the periods \eqref{eq:G}.
Proposition~\ref{prop:block} ensures that no word is counted twice.
\end{proof}

Thus \(W_2(1)=3\cdot8(Q^2-1)\). The words with no active block
contribute \((1+Z^N)^3\).

\section{Recovering the blocks and the permutation group}\label{sec:aut}

\subsection{A column rank criterion}
Let \(W=K\oplus K\) as a binary vector space and put
\(z(x)=(x,x^{-1})\). In \(W\oplus W\) use the embeddings
\[
 J_0(z)=(z,0),\qquad J_1(z)=(0,z),\qquad J_2(z)=(z,z).
\]
By the nondegenerate trace pairing and \eqref{eq:coupling}, the
columns of a generator matrix can be represented by
\begin{equation}\label{eq:columns}
 p_x=(e_j,J_j(z(x)))\in\F_2^3\oplus W\oplus W,\qquad x\in H_j,
\end{equation}
where \(e_j\) are the standard basis vectors. Write \(\rank(S)\)
for the binary dimension spanned by the columns with \(x\in S\).

\begin{lemma}\label{lem:rank}
If \(S\subseteq K^\times\) has size \(N\), then
\(\rank(S)\le2m+1\) if and only if \(S\) is one of \(H_0,H_1,H_2\).
Each \(H_j\) has rank \(2m+1\).

For \(m\ge10\) the same criterion holds if the \(e_j\) are
replaced by the three nonzero vectors of \(\F_2^2\), or omitted
altogether. The threshold, equal to the rank of a block, is
\(2m+1\) in the first case and \(2m\) in the second.
\end{lemma}
\begin{proof}
The affine span of \(z(H_j)\) is \(W\), since a nonzero linear
functional constant there would contradict the local uniqueness
in Proposition~\ref{prop:block}. For all three matrices write
\(S_j=S\cap H_j\) and \(r=2m+\delta\), where \(\delta=0\)
if the constant coordinates are omitted and \(\delta=1\) otherwise.
A full block spans \(J_j(W)\) together with its constant component
when present, so has rank \(r\). Any two of these spans intersect
trivially, since the corresponding constant vectors, when present,
are independent.

\smallskip
\noindent\emph{The case \(m\ge10\).}
An affine subspace of \(W\) of binary codimension \(c\) contains at most
\begin{equation}\label{eq:rankbound}
 2^{-c}\bigl(N+(2^c-1)2s\bigr)
\end{equation}
points of \(z(H_j)\). Indeed, its indicator is \(2^{-c}\) times a sum
of \(2^c\) signed characters. The trivial term sums to \(N\) and each
other term has absolute sum at most \(2s\) by Corollary~\ref{cor:blockbound}.

Suppose the rank of \(S\) is at most \(r\). Its largest part has
at least \(N/3\) columns. Since \(5N>42s\) for \(s\ge32\), the
bound \eqref{eq:rankbound} for \(c=3\) is smaller than \(N/3\).
The points \(z(x)\) of that part therefore have affine dimension
at least \(2m-2\). Differences of columns give at least this
rank, and a nonzero constant component adds one more. Thus the
part has rank at least \(r-2\). Four columns of another part
would have rank at least three, since they are distinct nonzero
binary vectors. Consequently the largest part contains at least
\(N-6>(N+2s)/2\) columns. Applying \eqref{eq:rankbound} for
\(c=1\) shows that its points affinely span \(W\). The part
already has rank \(r\), so \(S\) cannot meet another block.

\smallskip
\noindent\emph{The case \(m=6\).}
Distinct unordered pairs of distinct points of \(z(K^\times)\)
have distinct sums, since \(x+y\) and \(x^{-1}+y^{-1}\)
determine \(xy\). Suppose \(S\) has rank at most \(13\) and meets
several blocks. Let \(S_j\) be a largest part, of size \(u\ge7\)
and rank \(\rho\). Put \(a=21-u\) and let \(b\in\{1,2\}\) count
the other nonempty parts. Differences in \(S_j\) span dimension
\(\rho-1\), so \(\binom u2\le 2^{\rho-1}-1\). Thus \(6\le\rho\le12\),
the upper bound coming from the other constant coordinates.

Modulo \(J_j(W)\) the other two embeddings identify with the same
copy of \(W\), since \(J_0+J_1+J_2=0\). Their within-part differences
span at most \(13-\rho-b\) dimensions in the quotient, as the
\(b+1\) independent constant coordinates and the \(\rho-1\) differences
from \(S_j\) already account for \(\rho+b\) dimensions.
The within-part sums in the other blocks remain distinct
and nonzero in the quotient. Indeed, under the common identification
with \(W\) a collision would give equal pair sums of \(z(x)\)
for distinct pairs in \(K^\times\). By convexity,
\begin{equation}\label{eq:budget}
 a(a-2)\le a(a-b)\le 2b\sum_{i\ne j}\binom{|S_i|}{2}
 \le 2b(2^{13-\rho-b}-1)<2^{13-\rho}.
\end{equation}
If \(\rho=6\), then \(u\le8\), so \(a\ge13\), contradicting
\eqref{eq:budget}. For \(\rho\ge7\), the full block code has
parameters \([21,13,\ge4]\) by Proposition~\ref{prop:block}
and the local bounds in the proof of Theorem~\ref{th:six}.
Shortening on \(S_j\) leaves dimension \(13-\rho\) and length \(a\).
The binary Griesmer bound gives
\(a\ge\sum_{i=0}^{12-\rho}\lceil4/2^i\rceil\).
For \(7\le\rho\le12\) these bounds give \(a(a-2)\) at least
\(80,63,48,35,24,8\), respectively, each exceeding \(2^{13-\rho}\).
\end{proof}

\subsection{From block permutations to the inverse function}

\begin{proposition}\label{prop:group}
The group \(\autd\) is the group in \eqref{eq:group}, of order \(2mn\).
\end{proposition}
\begin{proof}
Scaling, inversion and squaring preserve \eqref{eq:block} and
\eqref{eq:coupling}, so the group in \eqref{eq:group} acts on \(D_m\).

Conversely, a permutation automorphism induces an invertible
linear map permuting the columns of a full-rank generator matrix.
By Lemma~\ref{lem:rank} it permutes the blocks, say by \(\rho\). The sum of all columns
in a block is \((e_j,0)\) since \(N\) is odd and both
\(\sum_{x\in H_j}x\) and \(\sum_{x\in H_j}x^{-1}\) vanish. The map
thus sends \((e_j,0)\) to \((e_{\rho(j)},0)\). The differences
within each block span \(J_j(W)\), so on these spaces the map is
\[
 J_j(z)\longmapsto J_{\rho(j)}(M_jz)
\]
for binary linear isomorphisms \(M_j\) of \(W\). Applying the map
to \(J_0(z)+J_1(z)+J_2(z)=0\) gives \(M_0=M_1=M_2=M\).

For the induced permutation \(\phi\) of \(K^\times\) we now have
\[
 M(x,x^{-1})=(\phi(x),\phi(x)^{-1}).
\]
Adjoin \(0\) with \(0^{-1}=0\) and \(\phi(0)=0\). Both components
are permutations of \(K\) of the form \(L_1(x)+L_2(x^{-1})\),
with \(L_i\) binary linear. By K\"olsch \cite[Theorem~6]{Koelsch},
one of \(L_1,L_2\) vanishes in each component since \(m\ge5\).
Invertibility of \(M\) forces the two components to use different
inputs. Composing with inversion if necessary, we have components
\(A(x),B(x^{-1})\) for linearized polynomials \(A,B\).

Write \(A(X)=\sum_{i=0}^{m-1}a_iX^{2^i}\) and similarly for \(B\).
Their product on the graph of inversion gives
\[
 \sum_{i,j}a_ib_j x^{2^i-2^j}=1\qquad(x\in K^\times).
\]
The nonzero residues \(2^i-2^j\bmod n\) for \(i\ne j\) are
pairwise distinct. Their circular binary strings consist of one
nonempty run of ones and one nonempty run of zeros, with the two
transitions specifying \(i,j\). Character independence now gives
\(a_ib_j=0\) for \(i\ne j\) and \(\sum_i a_ib_i=1\).
Thus \(A,B\) are monomials of the same degree with reciprocal
coefficients. The \(2m\) exponents \(\pm2^i\bmod n\) are distinct,
and the multiplier in Lemma~\ref{lem:frequency} normalizes this group.
\end{proof}

\section{Fields of definition and ideal classes}\label{sec:orbits}

Put \(d_t=[\F_2(t):\F_2]\). By \eqref{eq:transport} and
Proposition~\ref{prop:group}, two words of the same type \(f\) or
\(g\) are equivalent exactly when their parameters are Frobenius
conjugates. Inversion exchanges the two choices of \(j\) for type
\(g\). The respective orbit lengths are
\begin{equation}\label{eq:orbitlength}
 n d_t\quad\text{and}\quad 2n d_t.
\end{equation}

\subsection{Frobenius on a stratum}
Fix \(\tau\in\A\), choose \(\pi\) as in Proposition~\ref{prop:class},
and let \(R\) be any order on that stratum. Define
\[
 \pp_R=(2,\pi)R,\qquad
 \rho_R=\ord_{\Pic(R)}[\pp_R].
\]

\begin{proposition}\label{prop:pic}
All parameters in \(\X_\tau\) with ring \(R\) have \(d_t=\rho_R\).
Among endpoint words corresponding to this stratum, there are
\(h(\disc R)/\rho_R\) orbits under \(\G\). If \(\tau>s\) the same number counts
the \(\G\)-orbits of words of type \(f\) in this stratum. In either
case the orbit set is a torsor under
\(\Pic(R)/\langle[\pp_R]\rangle\).
\end{proposition}
\begin{proof}
Since \([R:\Z[\pi]]\) is odd, reduction modulo two gives
\[
 R/2R\simeq\F_2[X]/(X(X-1))\simeq\F_2\times\F_2.
\]
Thus \(\pp_R\) is an invertible prime of norm two. The element
\(\pi\) is a unit at the conjugate prime and has norm \(2^m\).
Since \(R\) is maximal at two, it follows that
\begin{equation}\label{eq:piideal}
                 (\pi)=\pp_R^m,\qquad \rho_R\mid m.
\end{equation}

Identify the endomorphism algebras by sending the \(Q\)-power
Frobenius to \(\pi\), as in Proposition~\ref{prop:class}. On the
classes with ring \(R\), we use the simply transitive action of
\(\Pic(R)\) by kernel quotients \cite[\S3 and Theorem~4.5]{Waterhouse}.
An invertible integral ideal \(I\) sends \([E]\) to \([E/E[I]]\),
where \(E[I]\) is the scheme-theoretic intersection of the kernels
of the endomorphisms in \(I\). The quotient isogeny intertwines the
two \(Q\)-power Frobenius maps, so these identifications of the
endomorphism algebras are compatible with the action. For the
ideal \(\pp_R=(2,\pi)R\), we have
\begin{equation}\label{eq:connected}
 E[\pp_R]=E[2]\cap\ker\pi=\ker(F_2\colon E\longrightarrow E^{(2)}).
\end{equation}
Indeed, multiplication by two factors as relative Frobenius followed
by Verschiebung, and \(\pi\) is a composite of \(m\) relative
Frobenius maps. Hence \(\ker F_2\) is contained in the intersection.
For an ordinary curve, \(\ker F_2\) is the connected component
of \(E[2]\) and has rank two. On the \'etale quotient of rank two,
\(\pi\) fixes the unique nonzero geometric point and hence is an
automorphism. This proves \eqref{eq:connected}.

The quotient \(E^{(2)}\) has the same trace as \(E\) and still has
full rational \(3\)-torsion. Since \(j(E^{(2)})=j(E)^2\),
\eqref{eq:tbij} identifies the action of \([\pp_R]\) with
\(t\mapsto t^2\). Thus \(t^{2^a}=t\) if and only if
\([\pp_R]^a\) fixes \([E]\), which by freeness is equivalent to
\(\rho_R\mid a\). This proves \(d_t=\rho_R\). Passing to the
orbits of this cyclic subgroup gives a torsor under
\(\Pic(R)/\langle[\pp_R]\rangle\), independently of the convention
for the ideal action. Equation~\eqref{eq:transport} identifies these
orbits with the stated word orbits.
\end{proof}

\begin{corollary}[An integer test for the orbit length]\label{cor:norm}
For an order \(R\) as in Proposition~\ref{prop:pic}, put
\(D=\disc R\). Then \(\rho_R\) is the least divisor \(a\) of \(m\) with
\begin{equation}\label{eq:norm}
 u^2+|D|v^2=2^{a+2}\qquad\text{for some odd integers }u,v.
\end{equation}
\end{corollary}
\begin{proof}
The prime \(\pp_R\) and its conjugate are coprime. A generator
of \(\pp_R^a\) has norm \(2^a\) and is not divisible by \(2\)
in \(R\). Conversely, an element of this norm outside \(2R\)
generates a power of just one of the two primes, since the order
is maximal at \(2\). Since \(D\equiv1\pmod8\), every element of
\(R\) has the form \((u+v\sqrt D)/2\) with \(u,v\) of the same parity.
The norm condition gives \eqref{eq:norm}. If \(u,v\) were both even,
the even norm would imply
that \(u/2,v/2\) have the same parity, giving an element of \(2R\).
Thus both must be odd, which also suffices to exclude \(2R\).
The two conjugate primes have inverse classes, and their common
order divides \(m\) by \eqref{eq:piideal}.
\end{proof}

\subsection{A uniform bound for descent near the Hasse bound}
At weight \(d+6\ell<N-s\), the defect \(e=2s-\tau_\ell=e_m+18\ell\)
is odd, with \(5\le e<s\) and \(e\equiv2\bmod3\). The following
bound also applies outside \(\X\).

\begin{theorem}[A linear bound for subfield descent]\label{th:uniform}
Let \(5\le e<s\) be odd with \(e\equiv2\pmod3\). If
\(t\in K^\times\) belongs to a proper subfield and
\(\abs{\Kl(t)}=2s-e\), then
\begin{equation}\label{eq:uniform}
                             m\le60e .
\end{equation}
Consequently, for every integer \(\ell\ge0\) with
\(e_m+18\ell<m/60\), all \(\G\)-orbits at weight \(d+6\ell\)
have size \(mn\). In particular this holds uniformly
for \(e_m+18\ell=o(m)\).
\end{theorem}
\begin{proof}
Choose a prime \(p\mid m/d_t\) and put \(k_0=\F_{2^{m/p}}\).
Since \(d_t\mid m/p\), the equation of \(E_{t,0}\) is defined over
\(k_0\). Its trace over \(K\) is \(-\Kl(t)\), the sum of the
\(p\)-th powers of its two Frobenius roots over \(k_0\).

\smallskip
\noindent\emph{Quadratic extension.}
For \(p=2\), put \(k=m/2\) and let \(v\) be the trace over
\(\F_s\). The lifted trace is \(v^2-2s\), giving \(v^2=e\)
or \(v^2=4s-e\). The former is impossible modulo three.
As \(v\) is odd, the latter requires
\begin{equation}\label{eq:quad}
 e\equiv7\pmod8,\qquad v^2+e=2^{k+2}.
\end{equation}
Since \(-e\equiv1\pmod8\), the quadratic order \(R'\) of
discriminant \(-e\) is maximal at two, and two splits in it.
The element
\(b=(v+\sqrt{-e})/2\) has norm \(2^k\) and lies outside \(2R'\).
As in the proof of Corollary~\ref{cor:norm}, its ideal is
\(\mathfrak q^k\) for one of the two primes above two.
Let \(c\) be the order of \([\mathfrak q]\) in \(\Pic(R')\)
and choose a generator \(\lambda=(a+b_0\sqrt{-e})/2\) of
\(\mathfrak q^c\). Its coefficients \(a,b_0\) are odd by the
same parity argument. Since \(c\mid k\) and \(R'\) has only
the units \(\pm1\), we have \(b=\pm\lambda^{k/c}\). Subtracting
conjugates gives
\begin{equation}\label{eq:lucas}
 1=\left|b_0\,\frac{\lambda^{k/c}-\bar\lambda^{k/c}}
                          {\lambda-\bar\lambda}\right|.
\end{equation}
Here \(\lambda,\bar\lambda\) are a Lucas pair. Their sum \(a\)
and product \(2^c\) are coprime and nonzero, and their ratio
cannot be a root of unity since their principal ideals have
different prime supports. The Lucas number in \eqref{eq:lucas}
is integral, so both it and \(b_0\) have absolute value one. By the primitive divisor
theorem \cite[Theorem~1.4]{BHV}, \(k/c\le30\).
A reduced positive definite form \([A,B,C]\) of discriminant
\(-e\) satisfies \(3A^2\le e\). With the boundary convention
\(-A<B\le A\), there are at most \(2A\) choices for \(B\), each
determining \(C\). Thus
\(c\le h(-e)\le\sum_{A\le\sqrt{e/3}}2A\le e\), giving \(m\le60e\).

\smallskip
\noindent\emph{Odd prime extension.}
Let \(m=2jp\) with \(j\) odd and put \(z=2^j\).
Negating both Frobenius roots over \(\F_{z^2}\) if necessary,
we obtain a pair \(\alpha,\bar\alpha\) satisfying
\[
 \alpha\bar\alpha=z^2,\qquad
 \alpha+\bar\alpha=v,\qquad
 \alpha^p+\bar\alpha^p=2z^p-e .
\]
The trace \(v\) is odd by ordinarity, hence \(\abs v<2z\)
by the Hasse bound. Choose conjugate complex
square roots \(\xi,\eta\) of \(\alpha,\bar\alpha\), so that \(\xi\eta=z\).
Then
\begin{equation}\label{eq:lehmer}
 e=-(\xi^p-\eta^p)^2=fU_p^2,\qquad
 f=2z-v,\qquad U_p=\frac{\xi^p-\eta^p}{\xi-\eta}.
\end{equation}
The quotient is symmetric and homogeneous of even degree \(p-1\)
in \(\xi,\eta\). It is therefore a polynomial over \(\Z\) in
\((\xi+\eta)^2=2z+v\) and \(\xi\eta=z\), hence an integer.
These last two quantities are coprime and nonzero. The square
roots are algebraic integers and \(\xi/\eta\) cannot be a root
of unity, since otherwise \(\xi/\eta+\eta/\xi=v/z\) would be
a rational algebraic integer, although \(v\) is odd and \(z\)
is even. Thus \((\xi,\eta)\) is a Lehmer pair, and \(U_p\) is its
\(p\)-th Lehmer number because \(p\) is odd.

Put \(B=\abs{U_p}\). Since \(e=fB^2\) is odd and congruent to
two modulo three, \(B\) is odd and \(3\nmid B\). Thus \(f\) is
positive, odd and congruent to two modulo three, so \(f\ge5\).
The power sums \(V_i=\alpha^i+\bar\alpha^i\) satisfy
\begin{equation}\label{eq:recurrence}
 V_0=2,\qquad V_1=2z-f,\qquad
 V_i=(2z-f)V_{i-1}-z^2 V_{i-2}\quad(i\ge2).
\end{equation}
Since \(2z\mid z^2\), reduction of \(V_p=2z^p-e\) modulo \(2z\)
gives \(2z\mid f^p-e\). Cancelling the odd factor \(f\) yields
\begin{equation}\label{eq:retain}
                 2^{j+1}\mid f^{p-1}-B^2 .
\end{equation}

Suppose first that \(B=1\). The primitive divisor theorem
\cite[Theorem~1.4]{BHV} gives \(p\le29\), since \(p\) is an odd
prime. By successive differences of squares,
\[
 j+1\le v_2(f^{p-1}-1)
      =v_2(f^2-1)+v_2(p-1)-1
      \le 4+\log_2(f+1).
\]
Indeed exactly one of \(f-1,f+1\) has valuation one, and
\(v_2(p-1)\le4\). For \(f\ge7\) this gives
\(j\le3+\log_2(f+1)\le f\). For \(f=5\), use \(v_2(24)=3\)
in the same equality to obtain \(j\le5\). Thus \(m=2jp\le58e\).

Now let \(B>1\) and choose a prime \(r\mid B\). It is odd.
Reduce modulo a prime above \(r\) in a field containing
\(\xi,\eta\). Both are units since \(\xi\eta=z\).
The ratio \(y=\xi/\eta\) satisfies
\(1+y+\cdots+y^{p-1}=0\). If \(y=1\), then \(r=p\).
Otherwise \(y\) has order \(p\). As \(y+y^{-1}=v/z\in\F_r\)
after reduction, \(y^r\) equals \(y\) or \(y^{-1}\), giving
\(p\mid r-1\) or \(p\mid r+1\). In all cases
\[
                     p\le B+1\le 4B/3 .
\]
If \(f^{p-1}=B^2\), then \(e=f^p\). Reducing
\eqref{eq:recurrence} modulo \(z^2\) gives
\[
 -e\equiv V_p\equiv(2z-f)^p
       \equiv-e+2pzf^{p-1}\pmod{z^2}.
\]
Hence \(z\mid 2pf^{p-1}\) and \(j=1\), which gives \(m<4e\).
Otherwise \eqref{eq:retain} bounds \(2^{j+1}\) by the larger of
\(f^{p-1}\) and \(B^2\). Thus
\begin{align*}
 m&\le\max\{2p(p-1)\log_2 f,\ 4p\log_2 B\}\\
  &\le\max\{(32/9)B^2f,\ (16/3)B^2\}<4e,
\end{align*}
where the last step uses \(f\ge5\). This proves \eqref{eq:uniform}
in every case.

If \(e_m+18\ell<m/60\), the weight is in the strict range and
\(m>6\). By \eqref{eq:twosums}, each corresponding parameter
has \(\abs{\Kl(t)}=2s-e_m-18\ell\). The bound just proved forces
\(d_t=m\), so \eqref{eq:orbitlength} gives the assertion.
\end{proof}

\subsection{Descent at the first two weights}
At \(m=6\) the parameters in \(\X_{\ts}\) have degree two by \eqref{eq:F64}.

\begin{theorem}\label{th:descent}
Assume \(m\ge10\) and let \(t\in K^\times\). Both \(d\) and
\(d+6\) lie below \(N-s\). If \(\abs{\Kl(t)}=2s-e_m\), then
\(\F_2(t)=K\). The same holds for \(\abs{\Kl(t)}=2s-e_m-18\)
unless \(m=18\). In that case the words of weight \(d+6=86\,706\)
form three \(\G\)-orbits of length \(18n\), one of length \(6n\)
and one of length \(3n\).
\end{theorem}
\begin{proof}
We have \(s>e_m+18\), since \(32>11+18\) at \(m=10\) and
\(s\ge128\) for \(m\ge14\). In the notation of Theorem~\ref{th:uniform} the two
lists of \(e\) are \(\{5,11,17\}\) and \(\{23,29,35\}\).
All six are squarefree.

In the quadratic case \eqref{eq:quad} leaves only \(e=23\).
For discriminant \(-23\) the class number is three
(Section~\ref{sec:six}). Either prime above two has class of
order three. Indeed, \((3+\sqrt{-23})/2\) has norm eight
and lies outside \(2R'\), whereas norm two is impossible. Thus in \eqref{eq:lucas} we may take this generator
or its conjugate, and \(k/c=m/6\) is odd and at most \(30\).

For this Lucas pair write \(L_0=0,\ L_1=1,\ L_i=3L_{i-1}-8L_{i-2}\).
For \(1\le h\le14\),
\begin{equation}\label{eq:lucasshort}
                  |L_{2h+1}|=1\quad\Longleftrightarrow\quad h=1 .
\end{equation}
Indeed, \(L_1=L_3=1\) and the odd subsequence has recurrence
coefficients \(-7,-64\), the sum and negative product of the
squares of the two roots. Thus \(L_{2h+1}\equiv(-7)^{h-1}
\pmod{64}\) for \(h\ge1\). Reduction modulo eight excludes
\(-1\), and \(-7=1-8\) has order eight modulo \(64\).
Only \(h=1,9\) remain. Modulo \(23\) the characteristic
polynomial has a repeated root \(3/2\) with square \(8\).
Hence \(L_{19}\equiv19\cdot8^9\equiv10\pmod{23}\).
Thus \eqref{eq:lucas} allows only \(k/c=1\) or \(3\), giving
\(m=6\) or \(18\).

For odd \(p=2h+1\), squarefreeness in \eqref{eq:lehmer} forces
\(U_p=\pm1,\ f=e\), and the primitive divisor theorem gives
\(p\le29\). We need three congruences for \(U_p\).
\begin{align}
 U_p&\equiv(-z)^h\pmod{4z-e},&
 U_p&\equiv pz^h\pmod e,\label{eq:twoends}\\
 U_p&\equiv(-e)^h+pz(-e)^{h-1}\pmod{z^2}.\label{eq:linearU}
\end{align}
For the first two, put \(\eta=-\xi\) or \(\eta=\xi\)
in the sum \(\sum_{i=0}^{2h}\xi^{2h-i}\eta^i\).
These substitutions evaluate its polynomial in
\(A=(\xi+\eta)^2=4z-e\) and \(z=\xi\eta\) at \(A=0,4z\),
respectively. For the last congruence, the recurrence
\(U_i=(\xi+\eta)U_{i-1}-zU_{i-2}\), \(U_0=0,\ U_1=1\),
gives \(U_p=A^h-(2h-1)zA^{h-1}\) modulo \(z^2\).
Expand \(A=4z-e\).

Since \(z\equiv e\equiv-1\pmod3\), we have \(3\mid4z-e\)
and \(U_p\equiv(-z)^h\equiv1\pmod3\). Hence \(U_p=1\).
The linear term in \eqref{eq:linearU} has valuation \(j\),
whereas the error is divisible by \(2^{2j}\). It follows that
\[
                   j=v_2((-e)^h-1).
\]
Factoring successive differences of squares gives \(v_2(e+1)\)
for odd \(h\) and \(v_2(e^2-1)+v_2(h)-1\) for even \(h\).
For the six defects, \(v_2(e+1)\le3\) and \(v_2(e^2-1)\le5\).
Since \(h\le14\), we have \(v_2(h)\le3\), so the odd integer
\(j\) belongs to \(\{1,3,5,7\}\).

If \(j=1\), then \(e<4z=8\) forces \(e=5\). Thus \(3\mid m=2p\),
giving \(p=3\) and \(m=6\), which is excluded. If \(j=3\), then \(3\mid m\) and \(e=5\) or \(23\).
For \(e=23\), we have \(A=9,\ z=8\). Up to simultaneous sign,
\(\xi,\eta\) have sum three and product eight, so \(U_p=L_p\).
Equation~\eqref{eq:lucasshort} gives \(p=3\).
For \(e=5\) the valuation forces \(v_2(h)=1\). Also
\((-8)^h\equiv1\pmod{27}\), so \(3\mid h\) by expanding
\((1-9)^h\). Thus \(h=6,\ p=13\), contrary to
\(p8^h\equiv1\pmod5\).

If \(j=5\) or \(7\), odd \(h\) is impossible since
\(v_2(e+1)\le3\) for all six defects. In particular \(p\ne3\). Thus \(3\nmid m\) and \(e\in\{11,17,29,35\}\).
For \(e\ne17\), \(v_2(e^2-1)=3\), forcing \(j=5,\ h=8,\ p=17\).
Then \(m=170\), so \(e=35\) and \(17\cdot32^8\not\equiv1\pmod5\),
contrary to \eqref{eq:twoends}. For \(e=17,\ j=7\) one again
gets \(h=8,\ p=17\), but \(238\equiv1\pmod3\) excludes \(e=17\).
Finally, if \(e=17,\ j=5\), then \(4z-e=111\) and
\eqref{eq:twoends} gives \(5^h\equiv1\pmod{37}\). The order
of \(5\) is \(36\), since \(5^{18}\equiv-1\) and
\(5^{12}\equiv10\pmod{37}\). This is impossible for \(h\le14\).
Thus for \(m\ge10\) descent is possible only at the second
weight with \(m=18\).

For \(m=18\) we have \(\tau_1=1001\) and
\(\Delta_{\tau_1}=-5175=-23\cdot15^2\). For a fundamental
discriminant \(D<-4\) the order class number formula \cite[Theorem~7.24]{Cox} is
\begin{equation}\label{eq:classorder}
 h(c^2D)=h(D)c\prod_{\substack{p\mid c\\p\text{ prime}}}
                   \left(1-\frac{(D/p)}{p}\right),
\end{equation}
where \((D/p)\) denotes the Kronecker symbol.
Here \(h(-23)=3,\ (-23/3)=1\) and \((-23/5)=-1\).
This formula and Corollary~\ref{cor:norm} give
\begin{center}\small
\begin{tabular}{@{}rrrrr@{}}
\toprule
\(\disc R\)&\(-5175\)&\(-575\)&\(-207\)&\(-23\)\\
\midrule
\(h(\disc R)\)&36&18&6&3\\
\(\rho_R\)&18&18&6&3\\
\(h(\disc R)/\rho_R\)&2&1&1&1\\
\bottomrule
\end{tabular}
\end{center}
For \(-207\) and \(-23\), the first solutions are
\(7^2+207=2^8\) and \(3^2+23=2^5\), respectively.
Smaller divisors of \(18\) give right sides below \(\abs{\disc R}\).
For \(-5175\) no proper divisor of \(18\) gives a large enough
right side in \eqref{eq:norm}. For \(-575\) only \(a=9\)
could do so. Then \(575v^2\le2^{11}\) forces \(v=\pm1\), and
\(2^{11}-575=1473\) is not a square.
The orders of discriminants \(-5175\) and \(-575\) therefore give
three orbits of length \(18n\) in total. The other two give one each, of
lengths \(6n\) and \(3n\), by Proposition~\ref{prop:pic}.
\end{proof}

\begin{corollary}\label{cor:classdivisibility}
Let \(m\ge10\) satisfy \eqref{eq:notation} and fix a root
\(\pi\) of \(X^2-\ts X+Q\).
For every order \(\Z[\pi]\subseteq R\subseteq\OO_{\Q(\pi)}\),
the class of \((2,\pi)R\) has order \(m\). In particular
\[
 m\mid h(\disc R).
\]
\end{corollary}
\begin{proof}
Each order occurs at trace \(\ts\) by Waterhouse's theorem
\cite{Waterhouse}. Then \(t=j(E)^{-1/2}\) satisfies
\(\abs{\Kl(t)}=\ts\) by \eqref{eq:countE}. By Theorem~\ref{th:descent},
\(t\) and \(j(E)\) both have degree \(m\). Thus the orbit of
the curve class under squaring has length \(m\). The kernel identity
\eqref{eq:connected} and the free ideal class action hold for every
order containing \(\Z[\pi]\), even when \eqref{eq:ring} fails.
The class of \((2,\pi)R\) consequently has order \(m\).
\end{proof}

\begin{proof}[Proof of Theorem~\ref{th:equiv}]
Proposition~\ref{prop:group} gives the full group.
For \(m\ge10\), Theorem~\ref{th:main} and \eqref{eq:transport}
give the equivalence criterion on \(\low\cup\edge\). For the minimum words, apply Proposition~\ref{prop:pic} and
Theorem~\ref{th:descent} to the orders satisfying \eqref{eq:ring}
at \(\ts\). Each contributes \(h(\disc R)/m\) orbits of size
\(mn\). Summing gives \(\Hh(\ds)/m\). The stabilizer of a minimum
word \(f_{t,a}\) has order two, generated by \(x\mapsto t/(a^2x)\),
which interchanges \(ax\) and \(t/(ax)\) and preserves the noncubes.

At \(m=6\) squaring is transitive on \(\X_{11}\) and on the three
values \(r\) in Theorem~\ref{th:six}. The number of active blocks
is invariant by Lemma~\ref{lem:rank}, giving two orbits of sizes
\(126,189\) with stabilizers of orders six and four.
\end{proof}

\begin{proof}[Proof of Theorem~\ref{th:short}]
Apply Theorems~\ref{th:weights} and~\ref{th:descent} with
\eqref{eq:orbitlength} for the second weight, and
Theorem~\ref{th:uniform} for the bound at a general weight.
\end{proof}

\section{Orbit counts by trace and degree}\label{sec:endpoint}

\subsection{Descent of the curve and of its torsion}
For \(a\mid m\) put \(K_a=\F_{2^a}\), \(q=2^a\) and \(b=m/a\).
Fix \(t\in\X\cap K_a^\times\) and the class \([E_t]\)
selected by Theorem~\ref{th:torsion}.

\begin{proposition}\label{prop:level}
The class \([E_t]\) has a model over \(K_a\). For any such model
the least extension degree for full rational \(3\)-torsion is
\[
 \begin{cases}
  2,& a\text{ odd},\\
  1,& a\text{ even and }t\in(K_a^\times)^3,\\
  3,& a\text{ even and }t\notin(K_a^\times)^3 .
 \end{cases}
\]
The last case requires \(3\mid b\). In particular \(\F_2(t)\) is
the smallest field of definition of the curve class inside \(K\).
\end{proposition}
\begin{proof}
Any \(K_a\)-model, if one exists, has the form \(E_{t,c}\)
with \(c\in K_a\) after a change of variables, since \(j=t^{-2}\). The division polynomial and ordinate tests in the proof of
Theorem~\ref{th:torsion} apply over every even-degree subfield of
\(K\), including \(\F_4\), where the parameter set is empty.

Suppose \(a\) is odd. Cubing permutes \(K_a^\times\), so write
\(t=h^3\) with \(h\in K_a^\times\). By the criterion for \(\X\),
\[
 0=\Tr_{K/\F_4}(h)=\frac{m}{2a}\Tr_{K_a/\F_2}(h)
                  =\Tr_{K_a/\F_2}(h).
\]
Indeed the fourth power generates \(\operatorname{Gal}(K_a/\F_2)\)
and \(m/(2a)\) is odd. The map \(u\mapsto u^4+u\) on \(K_a\) has
kernel \(\F_2\) and image the absolute trace kernel. Choose
\(u\in K_a\) with \(u^4+u=h\). The absolute traces of \(c\) and
\(u^3\) vanish over both \(K\) and \(\F_{q^2}\). Thus \(E_{t,0}\)
is a model and every \(E_{t,c}\) acquires full rational
\(3\)-torsion over \(\F_{q^2}\). Over \(K_a\) this is impossible by the
Weil pairing, since \(\F_4\) is not contained in \(K_a\).

Suppose \(a\) is even. Then \(b\) is odd, so the absolute trace
on \(K\) restricts to the absolute trace on \(K_a\). Choose \(c\in K_a\)
with \((-1)^{\Tr_{K_a/\F_2}(c)}=\eps(t)\). If \(t=h^3\) in \(K_a\),
then \(\Tr_{K_a/\F_4}(h)=\Tr_{K/\F_4}(h)=0\). Choose \(u\in K_a\)
with \(u^4+u=h\). The trace test for the ordinates already holds
over \(K_a\). If \(t\) is a noncube in \(K_a\), then \(X^3-t\) is
irreducible there and splits in \(K\), whence \(3\mid b\).
A root \(h\) has trace zero from \(\F_{q^3}\) to \(K_a\).
Applying the preceding cube case over \(\F_{q^3}\) gives full
rational \(3\)-torsion there. Conversely any field of rationality
of the torsion contains a cube root of \(t\) by \eqref{eq:division}
and the reciprocal-root argument. This proves minimality.

Minimality of the field of definition follows from
\(\F_2(j)=\F_2(t)\).
\end{proof}

\subsection{Counting orbits at a fixed trace}
Let \(V_i=V_i(v,q)\) be the \(i\)-th power sum of the roots of
\(X^2-vX+q\). Thus
\[
 V_0=2,\qquad V_1=v,\qquad V_i=vV_{i-1}-qV_{i-2}\quad (i\ge2).
\]
For \(\tau\in\A\) let \(C_\tau(a)\) count the classes in
\(\Efull\) of trace \(\tau\) with \(j\)-invariant in \(K_a\).
Since \(j=t^{-2}\), we have \(C_\tau(a)=\#(\X_\tau\cap K_a)\).

\begin{theorem}[Fixed parameters at a prescribed trace]\label{th:tracefixed}
Fix \(\tau\in\A\). For \(a\mid m\), put \(q=2^a\) and \(b=m/a\).
There is at most one positive odd integer \(v<2\sqrt q\) satisfying
\begin{equation}\label{eq:lifttrace}
                   \abs{V_b(v,q)}=\abs{\tau}.
\end{equation}
If no such \(v\) exists, then \(C_\tau(a)=0\). Otherwise
\begin{equation}\label{eq:subclass}
 C_\tau(a)=
 \begin{cases}
  \Hh((v^2-4q)/9),& a\text{ even and }3\nmid b,\\
  \Hh(v^2-4q),& a\text{ odd or }3\mid b .
 \end{cases}
\end{equation}
The number of \(\G\)-orbits of trace \(\tau\) and degree \(a\) is
\begin{equation}\label{eq:orbittrace}
            \frac1a\sum_{c\mid a}\mu(a/c)C_\tau(c)
\end{equation}
at the endpoint and, when \(\tau>s\), also at weight
\(N-(2s+\tau)/3\) among words of type \(f\). The respective
orbit lengths are \(2na\) and \(na\).
\end{theorem}

\begin{proof}
Fix a root \(\pi\) of \(X^2-\tau X+Q\), put \(\mathbb L=\Q(\pi)\),
and write \(\mathfrak P=(2,\pi)\OO_{\mathbb L}\). Since \(\tau^2-4Q\equiv 1\pmod8\) is an odd square
multiple of the field discriminant \(D_{\mathbb L}\), we have
\(D_{\mathbb L}\equiv 1\pmod8\). In particular, the only units of \(\OO_{\mathbb L}\)
are \(\pm1\). By \eqref{eq:piideal}, \((\pi)=\mathfrak P^m\)
in \(\OO_{\mathbb L}\).

Suppose \(t\) is counted by \(C_\tau(a)\) and its endomorphism
ring is \(R\). Proposition~\ref{prop:pic} gives
\(\rho_R\mid a\), so \(\pp_R^a=(\eta)\) for some \(\eta\in R\)
of norm \(q\). Its trace is odd, since its residues at the two
primes over two are zero and one. Changing sign, make the trace
\(v\) positive. Then \(v<2\sqrt q\) and
\(\eta^b=\pm\pi\), which gives \eqref{eq:lifttrace}.

Conversely suppose \eqref{eq:lifttrace} holds. Of the two roots
of \(X^2-vX+q\) choose \(\eta\) with \(\eta^b=\pm\pi\), which is
possible by the trace and norm of their \(b\)-th powers. Then
\(\Q(\eta)=\mathbb L\), since \(\eta^b\) is nonreal, and
\((\eta)=\mathfrak P^a\) in \(\OO_{\mathbb L}\). Two such generators
differ by a sign. Thus the positive trace \(v\) is unique.

For an order \(R\) contributing to \(\X_\tau\) we now have
\[
 \rho_R\mid a\quad\Longleftrightarrow\quad \eta\in R.
\]
The forward implication follows from uniqueness up to sign.
For the converse use maximality at two and the norm of \(\eta\)
to obtain \((\eta)=\pp_R^a\) in \(R\). Hence \(C_\tau(a)\)
counts precisely the classes whose endomorphism rings contain
both \(\eta\) and \(\beta=(\pi-1)/3\).

Write \(f_\eta,f_\beta\) for the conductors of \(\Z[\eta]\) and
\(\Z[\beta]\) in \(\OO_{\mathbb L}\), and set
\[
 U_b=\frac{\eta^b-\bar\eta^b}{\eta-\bar\eta}\in\Z .
\]
The equality \(\eta^b=\pm\pi\) gives
\(3f_\beta=\abs{U_b} f_\eta\) by discriminants.
Since an order of conductor \(f\) is \(\Z+f\OO_{\mathbb L}\),
the order generated by \(\eta,\beta\) has conductor
\[
 \gcd(f_\eta,f_\beta)=
   \begin{cases}
    f_\eta,&3\mid U_b,\\
    f_\eta/3,&3\nmid U_b .
   \end{cases}
\]
In the second case \(3\mid f_\eta\) follows from
\(3f_\beta=\abs{U_b} f_\eta\).

It remains to decide when \(3\mid U_b\). If \(a\) is odd, then
\(v^2-4q\equiv v^2+1\not\equiv0\pmod3\), whereas
\(\tau^2-4Q=U_b^2(v^2-4q)\) is divisible by nine.
If \(a\) is even, then \(b\) is odd and \(q\equiv1\bmod3\).
Here \(3\mid v\) would imply \(3\mid V_b(v,q)\) by the recurrence,
contrary to \(\tau\equiv2\bmod3\). Thus \(X^2-vX+q\) has a
repeated nonzero root \(v/2\) modulo three. Evaluating the
polynomial \(\sum_{i=0}^{b-1}\eta^{b-1-i}\bar\eta^i\) at this root
gives \(U_b\equiv b(v/2)^{b-1}\pmod3\).

Summing the class numbers over the overorders of the resulting
order gives \eqref{eq:subclass} by Proposition~\ref{prop:class}.
M\"obius inversion counts parameters of exact degree \(a\).
Each squaring orbit contains \(a\) such parameters and corresponds
to one orbit of each indicated type by \eqref{eq:transport}.
\end{proof}

\subsection{All traces at the endpoint}
Summing over traces removes the class numbers from the endpoint count.

\begin{theorem}\label{th:fixed}
For a divisor \(a\mid m\) put
\(F_m(a)=\sum_{\tau\in\A}C_\tau(a)=\#(\X\cap\F_{2^a})\).
Then
\begin{equation}\label{eq:fixed}
 F_m(a)=
 \begin{cases}
  2^{a-1}-1,&a\text{ odd},\\[2pt]
  (2^a-4)/12,&a\text{ even},\ 3\nmid m/a,\\[2pt]
  3\cdot2^{a-2}-1,&a\text{ even},\ 3\mid m/a .
 \end{cases}
\end{equation}
The number of \(\G\)-orbits of length \(2na\) on \(\edge\) is
\[
 B_m(a)=\frac1a\sum_{c\mid a}\mu(a/c)F_m(c).
\]
In particular the total number of endpoint orbits is
\begin{equation}\label{eq:burnside}
 \frac1m\sum_{a\mid m}\varphi(m/a)F_m(a).
\end{equation}
Here \(\mu\) and \(\varphi\) are the M\"obius and Euler functions.
\end{theorem}
\begin{proof}
Put \(q=2^a\). For odd \(a\), cubing permutes \(K_a^\times\).
The trace calculation in Proposition~\ref{prop:level} shows that
\(h^3\in\X\) exactly when \(h\in K_a^\times\) has absolute trace
zero. This gives \(q/2-1\) parameters. For even \(a\), cubing the
nonzero elements of \(\ker\Tr_{K_a/\F_4}\) gives \((q/4-1)/3\)
parameters. A noncube in \(K_a^\times\) acquires a cube root
in \(K\) exactly when \(3\mid m/a\). This root has trace zero
to \(K_a\), hence to \(\F_4\), so all \(2(q-1)/3\) noncubes then
contribute.

M\"obius inversion counts parameters of exact degree \(a\).
Each squaring orbit gives one orbit of length \(2na\) by
\eqref{eq:orbitlength}. For \eqref{eq:burnside} apply Burnside's
lemma to squaring on \(\X\), since \(\varphi(m/a)\) powers of
Frobenius have fixed field \(K_a\).
\end{proof}

\begin{corollary}\label{cor:orbitmass}
Let \(\mathcal R_\tau\) be the set of orders in
Proposition~\ref{prop:class}. For every \(a\mid m\),
\[
 \sum_{\tau\in\A}\
 \sum_{\substack{R\in\mathcal R_\tau\\\rho_R=a}}
 h(\disc R)=\sum_{c\mid a}\mu(a/c)F_m(c).
\]
\end{corollary}
\begin{proof}
Both sides count parameters of degree \(a\) by Proposition~\ref{prop:pic}
and Theorem~\ref{th:fixed}.
\end{proof}

\begin{example}[Orbit lengths at \(m=18\)]\label{ex:18}
The table compares the second weight (trace \(1001\)) with the
endpoint (all traces). Orbit counts refer to exact degree \(a\).
\[
\begin{array}{c|rrrrrr}
 a&1&2&3&6&9&18\\ \hline
 v\ (\tau=1001)&\text{--}&\text{--}&3&7&45&1001\\
 C_{1001}(a)&0&0&3&9&3&63\\
 \text{orbits at }\tau=1001&0&0&1&1&0&3\\ \hline
 F_{18}(a)&0&2&3&47&255&21845\\
 B_{18}(a)&0&1&1&7&28&1197
\end{array}
\]
The sign in \(V_3(7,64)=-1001\) explains the absolute value
in \eqref{eq:lifttrace}. The three parameters at \(a=9\) for this
trace already lie in \(\F_8\). At the endpoint \(F_{18}(6)=47\)
includes all \(42\) noncubes of \(\F_{64}^\times\) and five cubes.
There are \(1234\) endpoint orbits in all, compared with one
minimum orbit. Indeed, the reduced forms of discriminant \(-1135\)
have leading coefficients \(1,5\) once each and
\(2,4,8,10,11,13,16,17\) twice each, so \(h(-1135)=18\).
\end{example}

\section{Reconstruction from supports and their intersections}\label{sec:examples}

\subsection{The span of the minimum words}
Let \(D_m^0\) be the subcode of \eqref{eq:block} with all constants
zero. Recall the lifted even-weight code \(\widetilde{\mathcal B}\)
from Section~\ref{sec:trace}.

\begin{proposition}\label{prop:span}
The cyclic shifts of any two-block minimum word span \(D_m^{\min}\).
In fact
\[
 D_m^{\min}=
 \begin{cases}
 D_m^0,&m\equiv2,6\pmod{12},\\
 D_m^0\oplus\widetilde{\mathcal B},&m\equiv10\pmod{12},
 \end{cases}
 \qquad \dim D_m^{\min}=4m+2c_* .
\]
The minimum supports form a simple \(1\)-design in which each point
occurs \(A_d\,d/n\) times. They never form a \(2\)-design.
\end{proposition}
\begin{proof}
By scaling we may use \(a=1\) in \eqref{eq:minwords}.
The noncube indicator on \(K^\times\) equals \(x^N+x^{-N}\)
in characteristic two. After scalar extension to \(K\),
\(\widetilde{\mathcal B}\) is spanned by these two individual monomials,
and \(V\) by \(x^{\pm 2^i}\) for \(0\le i<m\).
By the proof of Proposition~\ref{prop:block}, the products of these
monomials span the scalar extension of \(D_m^0\). The \(4m\) residues
\(\pm N\pm2^i\) must be distinct since \(\dim D_m^0=4m\).
They are disjoint from \(\{\pm N\}\) by uniqueness of the block
representation. In the expansion of the word, every one of the
\(4m\) coefficients is nonzero since \(t\ne0\). The two extra
frequencies occur precisely for \(c_*=1\).
Cyclic translation acts on these monomials by distinct eigenvalues.
A Vandermonde matrix therefore gives the full indicated span, whose
dimension is unchanged by scalar extension. At length \(63\) the
additional minimum words have all constants zero.

Simplicity follows from binarity, and transitivity gives the
replication number. For \(m\ge10\) every minimum
support meets two blocks in \(d/2\) points each. If these supports
formed a \(2\)-design, the fraction of within-block pairs in a support
would equal the fraction among all coordinates. This gives
\[
 \frac{d-2}{2(d-1)}=\frac{N-1}{3N-1},
 \qquad\text{hence}\qquad d(N+1)=4N,
\]
which is impossible for \(d>4\). At \(m=6\) the required pair
multiplicity \(315\cdot12\cdot11/(63\cdot62)\) is nonintegral.
\end{proof}

\subsection{The Schur square and reconstruction}\label{sec:reconstruct}
Put \(M=\Dmin\). The multiplicative stabilizer of a code of full
support determines its decomposition into indecomposable summands
\cite{MZ}. Applied to \(M^{\star2}\), this recovers the three
blocks in \eqref{eq:block} for \(m\ge10\).

\begin{theorem}[The square of the minimum span]\label{th:square}
We have \(M^{\star2}=D_m^{\star2}\). For \(m\ge10\),
\[
 \dim M^{\star2}=3(2m^2-4m+1),\qquad
 \Stab(M^{\star2})=B(\Part).
\]
In particular, \(D_m=M+\Stab(M^{\star2})\) for \(m\ge10\).
For \(m=6\), \(M^{\star2}=\F_2^{63}\).
\end{theorem}
\begin{proof}
Let \(V_j=V|_{H_j}\), with \(V\) as in Section~\ref{sec:trace}.
By Proposition~\ref{prop:span}, \(M\) contains \(D_m^0\).
For distinct \(i,j,k\), take words in \(D_m^0\) supported on
\(H_i\cup H_j\) and \(H_j\cup H_k\), respectively. Their restrictions
to \(H_j\) can be prescribed independently in \(V_j\), by repeating
each coefficient pair on the other block of its word.
Their product vanishes off \(H_j\). Also \(V_j^{\star2}\) contains
\(V_j\) by binarity and contains \(1\) since, after scalar extension
to \(K\), the functions \(x\) and \(x^{-1}\) belong to \(V_j\).
Membership of a binary vector is unchanged by this extension.
Thus the block constants add nothing to the square, and
\[
 M^{\star2}=D_m^{\star2}=\bigoplus_{j=0}^2 V_j^{\star2}.
\]

Identify each block with \(H_0\) by scaling. Over \(K\) the
frequencies of \(V_j\) form \(S=\{\pm2^i:0\le i<m\}\) in
\(\Z/N\Z\) by Proposition~\ref{prop:block}. The frequencies of
\(V_j^{\star2}\) therefore form \(T=S+S\).
For \(m=6\), \(|S|=12>N/2\), so \(T=\Z/N\Z\) and the
square is the full space.

Assume \(m\ge10\). The elements of \(T\) are precisely the sums of
at most two signed powers of two in distinct, cyclically nonadjacent
positions. Equal positions cancel or carry, and adjacent positions
reduce by \(2^i+2^{i+1}=2^{i+2}-2^i\) and \(2^{i+1}-2^i=2^i\).
Conversely \(0\in T\) and \(S\subset T\) by doubling.

We use the following uniqueness criterion twice. Two cyclically
nonadjacent signed binary expansions that agree modulo \(N\) coincide
if together they have fewer than \(m/2\) nonzero digits.

Indeed, count transitions in the circular binary string of a
residue modulo \(n\). Represent zero by all zeros before addition
and all ones before subtraction. Adding or subtracting \(2^i\)
flips a cyclic interval of bits and adds at most two transitions.
The difference of the two expansions is zero modulo \(N\), so its
residue modulo \(n\) is \(0,N\) or \(2N\). The last two have \(m\)
transitions and are excluded. Rotate a position unused by either
expansion to the most significant position. Rotation preserves the
congruence modulo \(n\), and the resulting integers differ by at most
\(2^m-2<n\). They are therefore equal. Parity detects a nonzero
units digit, whose sign is determined modulo four by nonadjacency.
Removing the units digit and dividing by two proves the criterion
by induction.

Two representations of an element of \(T\) use at most four terms
in total, and \(4<m/2\). Consequently
\[
             |T|=1+2m+4m(m-3)/2=2m^2-4m+1 .
\]
The period group of \(T\) has order dividing both \(N\) and
\(|T|\), since \(T\) is a union of its cosets. For \(m=10\),
\(\gcd(161,341)=1\), so \(T\) has no nonzero period. For \(m\ge14\), a nonzero period \(p\)
would belong to \(T\). Outside its occupied positions and their
neighbors at least \(m-6\) positions remain. Choose two mutually
nonadjacent ones. Adding the corresponding powers to \(p\)
gives a nonadjacent expansion with three or four terms for an
element of \(T\). Its representation with at most two terms then
contradicts the criterion, since \(6<m/2\).

Over \(K\), test a multiplier \(\sum_u b_u x^u\) on each monomial
\(x^t\) with \(t\in T\). For fixed \(t\), the frequencies \(u+t\)
are distinct, so no cancellation is possible. The multiplier
preserves the local square exactly when \(u+T=T\) for each \(u\)
with \(b_u\ne0\). Thus every local multiplier is constant.
The direct sum gives the stated stabilizer, and
Propositions~\ref{prop:block} and~\ref{prop:span} give
\(D_m=M+B(\Part)\).
\end{proof}

More generally, let \(P,P'\) be permutations fixing each \(H_j\)
setwise and inducing automorphisms of \(V_j\). The two restrictions
on a common block can still be prescribed independently, so
\[
          (PM)\star(P'M)=(PD_m)\star(P'D_m)=M^{\star2}.
\]

\begin{proof}[Proof of Theorem~\ref{th:recover}]
For \(m\ge10\), form \(U=M^{\star2}\) from the incidence vectors.
Since \(\langle b\star u,v\rangle=\langle b,u\star v\rangle\),
the condition \(b\star U\subseteq U\) is equivalent to
\(b\perp U\star U^\perp\). Thus
\[
       \Stab(U)=(U\star U^\perp)^\perp=B(\Part)
\]
by Theorem~\ref{th:square}. In any generator matrix for this space,
two columns coincide precisely when their coordinates lie in the
same block.
Equivalently, Lemma~\ref{lem:rank} and Proposition~\ref{prop:span}
identify the blocks as the \(N\)-subsets of column rank at most
\(\dim(M)/2\) in a generator matrix of \(M\).

At \(m=6\) the columns of \(\Dmin\) are \(J_j(z(x))\).
We first recognize triples of columns summing to zero. They
cannot meet two blocks because the corresponding spaces intersect
trivially. A triple meeting all three would require the same
\(z(x)\) in each block. Within a block the two equations
\[
 x+y+w=0,\qquad x^{-1}+y^{-1}+w^{-1}=0
\]
are equivalent to \(\{x,y,w\}=x\F_4^\times\), by setting
\(w=x+y\). These triples partition the coordinates, since
\(\F_4^\times\subset H_0\).

Give \(W\) the \(\F_4\)-structure
\(\lambda\cdot(u,v)=(\lambda u,\lambda^2v)\). Each triple
consists of the nonzero vectors on a line over \(\F_4\).
In a block the seven lines span dimension six over \(\F_4\),
since their binary span is \(W\). For any choice of one
representative on each line, the unique relation up to scalar
uses all seven representatives. Indeed,
\(H_j=\gamma^j\F_8^\times\F_4^\times\), and the seven
representatives \(z(\gamma^j v)\), \(v\in\F_8^\times\), sum
to zero. Thus any six lines in the block are independent.

We claim that seven triples have binary rank \(12\) exactly
when they constitute a block. Seven lines meeting just two
blocks are independent. If they meet three blocks, write
\(u\ge v\ge w>0\) for the numbers of lines in the three parts.
A dependence would give a common nonzero vector in the three
spans in \(W\), because the images under the \(J_j\) sum to zero
exactly when their arguments agree. But \(v+w=7-u\le4\).
Comparing the two smaller parts would give a vanishing sum
of at most four distinct vectors \(z(x)\) from distinct triples, since each nonzero scalar multiple
remains in its own triple.
One or two terms cannot vanish, three would belong to
one triple, and four contradict the pair-sum property in
Lemma~\ref{lem:rank}. Thus a set of seven triples meeting more than one block has
binary rank \(14\). Both tests use only the incidence vectors.

Now Propositions~\ref{prop:block} and~\ref{prop:span} give
\(D_m=\Dmin+B(\Part)\). Every permutation preserving \(\Min\)
preserves both summands. Conversely \(D_m\) and \(\Dmin\)
have the same minimum supports, and those supports span \(\Dmin\).
This proves \eqref{eq:recover}.

It remains to classify the cyclic supercodes. Over \(K\) a
generator of \(\ncycle\) has the monomials \(x^i\) as eigenvectors
with distinct eigenvalues. A binary cyclic supercode of dimension
\(4m+3\) therefore adds \(3-2c_*\) frequencies, closed under doubling.
An orbit of size \(k\) satisfies \((2^k-1)i\equiv0\pmod n\).
The only orbits of sizes one and two are \(\{0\}\) and \(\{N,-N\}\).
Thus for \(c_*=1\) we add \(0\), and for \(c_*=0\) we add
\(\{0,N,-N\}\) or one orbit of size three. The latter orbits exist
exactly when \(7\mid n\), equivalently \(3\mid m\), and are
\(Q_{n/7}\) and \(Q_{-n/7}\). Then \(c_*=0\) and all frequencies of
\(\Dmin\) have doubling orbit size \(m\) by Proposition~\ref{prop:span}.
Only the choice giving \(D_m\) is closed under negation. This proves
uniqueness under \(\Aut(\Min)\), which contains \(\Di\). Conversely,
any binary code with minimum support family \(\Min\) contains
\(\Dmin\), since each binary word is determined by its support.

Suppose \(3\mid m\). Inversion exchanges the two other codes.
Both are even since they lack frequency zero, whereas \(D_m\)
contains the all-one word. To compare minimum supports it suffices
to show
\[
 \wt(c+h)>d,\qquad c\in D_m^0,\qquad
 h(x)=\Tr_{\F_8/\F_2}(b x^{n/7}),\quad b\in\F_8^\times .
\]
Indeed these \(h\), together with zero, constitute the binary
space with frequencies \(Q_{n/7}\).

For \(m\ge18\), the map \(x\mapsto x^{n/7}\) sends \(\gamma^3\)
to an element of order seven. It therefore maps each block onto
\(\F_8^\times\), with fibers the cosets of \(J=(K^\times)^{21}\).
Thus \(\wt(h|_{H_j})=4N/7\) and \(|J|=N/7\).
On a block \(H_j\) active in \(c\), put \(F(x)=(-1)^{c(x)}\).
Since \(h\) is constant on each \(J\)-coset, we can replace
\(F(x)\) in the sum below by \(|J|^{-1}\sum_{\lambda\in J}F(\lambda x)\).
Cauchy--Schwarz and expansion of the square give
\[
 \left|\sum_{x\in H_j}(-1)^{h(x)}F(x)\right|^2
 \le \frac{N}{|J|}\sum_{\lambda\in J}\sum_{x\in H_j}F(x)F(\lambda x)
 \le N(7+2s)<N^2/9.
\]
For \(\lambda\ne1\) the inner sum has nonzero coefficient pair
\(((1+\lambda)a_j,(1+\lambda^{-1})b_j)\), so
Corollary~\ref{cor:blockbound} applies. The strict inequality uses
\(N>9(7+2s)\) for \(s\ge512\). Each active block therefore contributes
more than \(N/3\), and each inactive block contributes \(4N/7\).
Hence \(\wt(c+h)>N\).

For \(m=6\) write \(x=yv\) with \(y\) in the subgroup \(Y\) of
order nine and \(v\in\F_8^\times\). Scaling lets us take
\(h(yv)=\operatorname{tr}(v)\), where \(\operatorname{tr}=\Tr_{\F_8/\F_2}\),
since \(x^9=v^2\). The frequencies \(\pm21\pm2^i\) congruent to
one modulo nine are \(10,19,37,46\), with residues \(3,5,2,4\)
modulo seven. Their doubling orbits exhaust the frequencies of \(c\).
Hence
\[
             c(yv)=\Tr(yv^2P(v)),\qquad P\in K[X],\quad \deg P\le3 .
\]
Here the coefficients of \(P\) are arbitrary because the four
orbits are disjoint and each has size six.
Since the elements of \(\F_4^\times\) sum to zero, \(c\) has even
weight on each triple \(y\F_4^\times v\). For each of the four
\(v\) of trace one, all three triples have odd weight in \(c+h\).
Equality in \(\wt(c+h)\ge12\) requires \(c\) to vanish on the
other three cosets \(vY\). Since \(Y\) spans \(K\) over \(\F_2\)
(a generator has degree six), \(P\) must vanish at all three roots
of \(X^3+X+1\). Thus \(P(X)=a(X^3+X+1)\) for some \(a\in K\).
As \(\operatorname{tr}(v)=v+v^2+v^4\), this gives
\(v^2P(v)=av\operatorname{tr}(v)\).

If \(a=0\) then \(\wt(c+h)=36\). Otherwise the four cosets \(avY\)
with \(\operatorname{tr}(v)=1\) are distinct. The kernel of
\(\Tr_{K/\F_4}\) meets at least four of the seven cosets of \(Y\).
Indeed it contains the three roots of \(X^3+X+1\) in \(\F_8\)
and a generator \(\xi\) of \(Y\), since \(\xi+\xi^4+\xi^7=0\).
These give four different cosets because \(Y\cap\F_8^\times=\{1\}\).
Two sets of four among seven cosets must intersect, so some
\(ayv\) with \(\operatorname{tr}(v)=1\) lies in this kernel. By transitivity of trace, \(c\) vanishes on the whole
triple \(y\F_4^\times v\), which then contributes three to
\(\wt(c+h)\). This excludes equality.
\end{proof}

\begin{corollary}[Distinguishing the cyclic extensions]\label{cor:square}
If \(3\mid m\) and \(m\ge18\), each of the two other codes in
Theorem~\ref{th:recover} has Schur square dimension \(6m^2+9\),
exceeding that of \(D_m\) by \(12m+6\). At length \(63\) all three
squares are the full space.
\end{corollary}
\begin{proof}
At length \(63\) all three codes contain \(M\), whose square
is the full space by Theorem~\ref{th:square}.
For \(m\ge18\) inversion exchanges the two codes, so consider
the one obtained by adjoining \(P=\{n/7,2n/7,4n/7\}\) to the
frequencies \(F=\{\pm N\pm2^i:0\le i<m\}\) of \(M\).

Modulo \(N\), no element of order seven is a sum of at most
three signed powers of two. Indeed, a gap of length at least
\(m/3\) between successive occupied positions on the circle lets
us rotate all exponents into \([0,2m/3]\). Rotation preserves the
order, yet the resulting integer has absolute value at most
\(3\cdot2^{2m/3}<N/7\). The inequality holds at \(m=18\), and
\((2^m-1)/2^{2m/3}\) is increasing.

Since \(n/7=3N/7\), the subgroup it generates maps injectively
modulo \(N\).
If \(p+F\) met \(F+F\) for \(p\in P\), then \(p\bmod N\) would be
a sum of three signed powers. If \(p+F\) met \(p'+F\) for distinct
\(p,p'\in P\),
then \((p-p')\bmod N\) would be a sum of two. Both are impossible.
The six nonzero elements of that subgroup form \(P+P\).
They avoid \(F+F\) by the same argument, and avoid \(P+F\) since no element of \(F\) reduces to zero or to
an element of order seven. This adds \(3\cdot4m+6\) frequencies.
\end{proof}

For instance, at \(m=18\) the three codes share all
\(18(2^{18}-1)=4\,718\,574\) minimum supports
(Example~\ref{ex:18}). Their square dimensions are \(1731,1953,1953\).

\smallskip
\noindent\emph{Nonuniqueness without symmetry.}
For \(m\ge10\) and a unit vector \(\mathbf e_x\), set
\(T_x(c)=c+(\sum_y c(y))\mathbf e_x\). Since \(d>1\),
\(\ker T_x=\langle\mathbf e_x\rangle\) meets \(D_m\) trivially.
Even words are fixed. By Theorem~\ref{th:weights}, odd words map
to weight at least \(N-s-1>d\), since \(N-s-d=(s-e_m)/3\ge7\).
Thus \(T_x(D_m)\) has the same parameters and minimum supports
but is even, whereas \(D_m\) contains the all-one word of odd weight.

\subsection{The binary Gram matrix of the translates}\label{sec:binary}
\begin{proof}[Proof of Theorem~\ref{th:Gram}]
By Theorem~\ref{th:recover}, \(\Aut(\Min)=\G\). The quotient
\(\G/\ncycle\) is abelian, and the commutator of squaring with
multiplication by \(\lambda\) is multiplication by \(\lambda\).
Hence \(\Gamma_0=\ncycle\). For \(\sigma\in\G\), the equality
\(B_{\sigma S}(g,h)=B_S(\sigma^{-1}g\sigma,\sigma^{-1}h\sigma)\)
shows that equivalent supports give permutation-similar matrices.

Write \(\one_S(x)=\sum_{i\bmod n}b_ix^i\) on \(K^\times\).
Character orthogonality and \(n=1\) in \(K\) give
\[
 B_S(g,h)=\sum_{x\in K^\times}\one_S(x/g)\one_S(x/h)
         =\sum_{i\bmod n} b_i b_{-i}(h/g)^i .
\]
Thus the characters \(h\mapsto h^{-i}\) form an eigenbasis
with eigenvalues \(b_i b_{-i}\).

Let \(H_j\) be the inactive block and \((a,b)\) the common
pair on the two active blocks. Write \(\zeta=\gamma^N\).
The indicator of their union is
\(\zeta^{-j}x^N+\zeta^jx^{-N}\). The block constants contribute
only at \(0,\pm N\). At the other frequencies the coefficients
come from
\[
 (\zeta^{-j}x^N+\zeta^jx^{-N})
 \sum_{u=0}^{m-1}\bigl(a^{2^u}x^{2^u}+b^{2^u}x^{-2^u}\bigr).
\]
The \(4m\) exponents are distinct by Proposition~\ref{prop:span}.
At each of the four exponents for a fixed \(u\),
\(b_i b_{-i}=(ab)^{2^u}=t^{2^u}\).
For a word of type \(f\), the block constants contribute
\(2c_B(t)\) eigenvalues equal to one. For type \(g\) they
are the indicator of a single block, giving three such
eigenvalues. Put \(q_S=2c_B(t)\) or \(3\), respectively.
Each conjugate of \(t\) occurs \(m/d_t\) times as \(u\) runs
from \(0\) to \(m-1\), with four frequencies for each occurrence.
Writing \(M_t\) for its monic minimal polynomial over \(\F_2\), we obtain
\begin{equation}\label{eq:Gramchar}
 \det(XI-B_S)=X^{n-4m-q_S}(X+1)^{q_S}
                    M_t(X)^{4m/d_t}.
\end{equation}
Since \(m/2\) is odd, the relative trace to \(\F_4\) fixes
every cube root of unity. None is in the image of \(v\mapsto v^4+v\).
Thus \(1\notin\X\), and \(t\ne0,1\) makes \(M_t\) the required
factor. Its roots are the conjugates of \(t\), giving the equivalence
criterion by Theorem~\ref{th:equiv}.
\end{proof}

For a smaller determinant, factor the matrix \(U\) with rows
\(\one_{gS}\), \(g\in\ncycle\), as \(U=LV\), taking the rows of
\(V\) to be a basis of the row space. The character expansion
gives \(r=\rank U=4m+q_S\). By \(\det(I+AB)=\det(I+BA)\),
\[
 \det(XI_n-B_S)=X^{n-r}\det(XI_r-VV^{\mathsf T}L^{\mathsf T}L).
\]
At the minimum for \(m\ge10\), \(d_t=m\). Removing the powers of
\(X\) and \(X+1\) leaves \(M_S^4\). Divide all exponents by four
to recover \(M_S\). For \(m=22\) we need only \(r=90\).

\begin{corollary}\label{cor:sixGram}
At length \(63\) the characteristic polynomial of \(B_S\) also
distinguishes the two minimum orbits.
\end{corollary}
\begin{proof}
For the two-block family, the calculation of \eqref{eq:Gramchar}
applies unchanged
and all eigenvalues belong to \(\F_4\) by \eqref{eq:F64}.
For the other family put \(\zeta=\gamma^N\) and write
\(a_j=A_+\zeta^j+A_-\zeta^{-j}\)
and \(b_j=B_+\zeta^j+B_-\zeta^{-j}\), using the two zero sums
in \eqref{eq:coupling}. The eigenvalues at \(1+N,1-N\) are
\(A_+B_-,A_-B_+\), respectively. Their sum is
\(\sum_j a_jb_j=r^4\) by Theorem~\ref{th:six}. This element
of \(\F_8\) lies outside \(\F_4\), so the two spectra differ.
\end{proof}

\subsection{Recovery from one indexed row}
Since \(B_S(g,h)=B_S(1,g^{-1}h)\), one indexed row determines
the matrix. Put \(S^{(2)}=\{x^2:x\in S\}\) and
\[
 P(S)=\{z\in K^\times:\abs{S\cap zS}\text{ is odd}\},\qquad
 \sigma_i(S)=\sum_{x\in S}x^i .
\]

\begin{proposition}[Cyclic and dihedral recovery]\label{prop:row}
For a support \(S\) of either type in Proposition~\ref{prop:words},
the field coordinates of Section~\ref{sec:trace} give
\begin{equation}\label{eq:onesigma}
 \sum_{z\in P(S)}z^{N+1}
 =\sigma_{N+1}(S)\sigma_{-N-1}(S)=t .
\end{equation}
If \(S=\supp f_{t,a}\), then, with \(\eta=t/a^2\),
\begin{equation}\label{eq:onerow}
 S=\eta S^{-1},\qquad
 P(S)=\eta^{-1}S^{(2)}=\supp f_{t^2,t}.
\end{equation}
For an endpoint support \(S=\supp g_{t,a,j}\),
\begin{equation}\label{eq:endrow}
 \one_{P(S)}(z)=\one_{H_0}(z)+
 \one_{\{z\notin H_0\}}\Tr\bigl(t(z+z^{-1})\bigr).
\end{equation}
For supports \(S,T\) of type \(f\), we have \(P(S)=P(T)\)
exactly when \(T\in\ncycle S\). For endpoint supports,
\(P(S)=P(T)\) exactly when \(T\in\Di S\). Thus each endpoint
row occurs on two cyclic orbits interchanged by inversion.
\end{proposition}
\begin{proof}
Each ratio \(z=x/y\) for \(x,y\in S\) occurs \(\abs{S\cap zS}\)
times. Summing \((x/y)^{N+1}\) in characteristic two gives
\eqref{eq:onesigma}, since \(\sigma_i(S)=b_{-i}\) and
\(b_{N+1}b_{-N-1}=t\) by the proof of Theorem~\ref{th:Gram}.

For a word of type \(f\), the involution \(x\mapsto\eta/x\)
interchanges \(y=ax\) and \(t/y\) and preserves the noncubes
since \(t\) is a cube. Thus \(S=\eta S^{-1}\), and
\(x\mapsto z\eta/x\) interchanges \(S\) and \(zS\). It pairs
off their intersection except for the possible fixed point
\(x^2=z\eta\). Hence \(P(S)=\eta^{-1}S^{(2)}\), and
\eqref{eq:transport} gives the last equality in \eqref{eq:onerow}.
Taking square roots recovers \(\eta^{-1/2}S\).

At the endpoint expand \(B_S(1,z)=\sum_i b_i b_{-i}z^i\).
The terms at \(0,\pm N\) give \(1+z^N+z^{-N}=\one_{H_0}(z)\).
Grouping the other terms by their four exponents for each
Frobenius power gives \((z^N+z^{-N})\Tr(t(z+z^{-1}))\), proving
\eqref{eq:endrow}. Equal rows therefore correspond to equal
parameters by \eqref{eq:onesigma} and \eqref{eq:endrow}. By
Theorem~\ref{th:main} each such parameter indexes two cyclic
orbits interchanged by inversion. Translation and inversion preserve
the row since the group is abelian and
\(\abs{S\cap zS}=\abs{S\cap z^{-1}S}\).
\end{proof}

An origin for the regular action identifies the coordinates with
\(\Gamma_0\) up to translation. Only the evaluation of \(t\)
in \eqref{eq:onesigma} needs field labels.

\subsection{Intersection frequencies without group labels}\label{sec:intersections}
For \(m\ge10\) and \(\ell\ge0\) with \(w_\ell=d+6\ell<N-s\), put
\begin{equation}\label{eq:incidence}
 I_\ell(S)=\#\{T\in\Min:|S\cap T|=d-w_\ell/2\},\qquad S\in\Min.
\end{equation}
Here \(T\) ranges over all minimum supports, and the indices
are discarded. Equivalently, \(I_\ell(S)\) counts the minimum
words whose sum with \(\one_S\) has weight \(w_\ell\).
It is constant on each \(\G\)-orbit.

\begin{proposition}\label{prop:incidence}
Let \(m\ge10\), \(t\in\X_{\ts}\) and \(S=\supp f_{t,1}\).
If \(\ell\not\equiv c_*\pmod2\), then \(I_\ell(S)=0\).
Otherwise
\begin{equation}\label{eq:quadratics}
 I_\ell(S)=
 \sum_{\substack{u\in\X_{\ts}\\ z\in\X_{\tau_\ell}}}
 \#\{a\in H_0:1+a\in H_0,\ ta^2+(t+u+z)a+u=0\}
\end{equation}
and
\begin{equation}\label{eq:incparity}
 I_\ell(S)\equiv
 \#\{u\in\X_{\ts}:t+u\in\X_{\tau_\ell}\}\pmod2 .
\end{equation}
\end{proposition}
\begin{proof}
Each \(T\in\Min\) is uniquely of the form \(\supp f_{u,a}\)
by Corollary~\ref{cor:minwords}. If the inactive blocks differ, then \(a\notin H_0\).
The pairs \((1,t)\) and \((a,u/a)\) differ on the common active
block, so the sum has three active blocks and weight greater than \(N\). Thus every contributing
\(T\) has \(a\in H_0\).

The constants cancel, leaving the pair \((1+a,t+u/a)\).
By Proposition~\ref{prop:words} the sum has weight \(w_\ell\)
precisely when
\[
 1+a\in H_0,\qquad z=(1+a)(t+u/a)\in\X_{\tau_\ell},
 \qquad c_B(z)=0 .
\]
By \eqref{eq:twosums}, \(\eps(z)\) changes sign with each step
of \(18\) in the trace, so \(c_B(z)\equiv c_*+\ell\pmod2\).
Clearing the denominator gives \eqref{eq:quadratics}, since
\(T\) determines \(u,a\) and hence \(z\).

The two roots \(a,a'\) satisfy \(aa'=u/t\) and
\((1+a)(1+a')=z/t\). Both products are cubes, so distinct roots in \(K\) pass
or fail the coset tests together.
A double root occurs exactly when \(z=t+u\). Then
\(a^2=u/t\) and \((1+a)^2=z/t\), so the root contributes
once. This proves \eqref{eq:incparity}.
\end{proof}

\subsection{Cubic residues and the endomorphism ring}
For a support in the range of Theorem~\ref{th:Gram},
define
\begin{equation}\label{eq:gcdcount}
 \nu(S)=\frac{\deg\gcd(X^N-1,M_S(X^4+X^3))}{\deg M_S}.
\end{equation}

\begin{theorem}\label{th:cubes}
Let \(S\) be as in Theorem~\ref{th:Gram} and let \(E\)
represent the corresponding curve class of trace \(\tau\).
Write \(R=\End_K(E)\) and let \(\pi\) be the \(Q\)-power Frobenius of \(E\).
Put \(\beta=(\pi-1)/3\). The number \(\nu(S)\) counts
the order-three subgroups \(C\) of \(E\) for which \(E/C\)
has full rational \(3\)-torsion. More precisely,
\begin{equation}\label{eq:nu}
 \nu(S)=
 \begin{cases}
  4,&3\mid [R:\Z[\beta]],\\
  1+\left(\frac{\deltat}{3}\right),&3\nmid [R:\Z[\beta]],
 \end{cases}
\end{equation}
where the symbol in the second line is the Legendre symbol,
including value zero.
\end{theorem}
\begin{proof}
The roots of \(X^N-1\) are simple and form \(H_0\).
Since squaring permutes the conjugates of \(t\), the roots of
\(M_S\) are also the conjugates of \(t^2\). For distinct roots
\(u\) the quartics \(X^4+X^3+u\) have disjoint root sets.
Squaring permutes these sets transitively and preserves \(H_0\). Thus \(\nu(S)\) counts
the roots in \(H_0\) of \eqref{eq:division}, whose four roots index
the lines in \(E[3]\).

We compute the abscissa map for the quotient by \(C\), allowing
also the cyclic kernels of order five in Lemma~\ref{lem:isog5}.
Let \(d_C=|C|\in\{3,5\}\), let \(A_C\) be the set of abscissas
of its nonzero points, and write \(t'\) for the parameter
of \(E'=E/C\). Translation by the nonzero point \(T=(0,t)\) of
order two acts by \(X\mapsto t/X\). The quotient map \(\phi\)
takes \(T\) to the corresponding point of \(E'\) and commutes with
negation. Hence the pullback of the abscissa on \(E'\) is a rational
function of \(X\). It has double zeros at \(T+C\) and double poles
at \(C\) by separability. Since \(\operatorname{div}(X)=2(T)-2(O)\),
it is a nonzero constant times
\[
             \Phi_C(X)=X\prod_{a\in A_C}\left(\frac{X+t/a}{X+a}\right)^2.
\]
Commuting with duplication \(X\mapsto X^2+t^2/X^2\) and comparing
leading coefficients at infinity gives \(c=c^2\) for this constant,
so \(c=1\). Commuting with translation by \(T\) now gives
\begin{equation}\label{eq:oddquotient}
       t'=\Phi_C(X)\Phi_C(t/X)=t^{d_C}\bigg/\prod_{a\in A_C}a^4 .
\end{equation}
For a line \(C\subset E[3]\) with abscissa \(r\), this and
\(t^2=r^3(r+1)\) yield
\begin{equation}\label{eq:threequotient}
                 t'=t^3/r^4,\qquad (t')^2=r(r+1)^3 .
\end{equation}

In particular \(t'\) is a cube precisely when \(r\) is a cube.
The quotient has the same number of rational points as \(E\),
so it has a rational point of order three. Given one rational
root of its division quartic, all four roots are rational
exactly when \(t'\) is a cube, by the reciprocal equation in
the proof of Theorem~\ref{th:torsion}. The four ordinate tests
then agree. Since one nonzero point is rational, all eight are.

To count these lines a second way, take \(P\in E(\overline K)\)
with \(3P\in C\). The points \(\phi(P)\) so obtained exhaust
\(E'[3]\). Since \((\pi-1)P=\beta(3P)\), all these images are
rational precisely when \(\beta C\subseteq C\). Indeed, \(3P\) runs
through \(C\) by surjectivity of \([3]\) over \(\overline K\).
It remains to count the invariant lines of \(\beta\) on \(E[3]\).
This operator is scalar exactly when \(\beta-a\) factors through
\([3]\) for some integer \(a\), or equivalently when
\(\beta\in\Z+3R\). In a basis \(1,\omega\) of \(R\) the
absolute value of the coefficient of \(\omega\) in \(\beta\)
is \([R:\Z[\beta]]\). This proves the first case of
\eqref{eq:nu}. Otherwise \(\beta\) is nonscalar and satisfies
its monic quadratic equation of discriminant \(\deltat\)
modulo three. Its minimal polynomial has degree two, so it has
one invariant line per distinct root in \(\F_3\). This proves
the second case.
\end{proof}

\begin{example}[The role of the endomorphism ring]\label{ex:22}
For \(m=22\) we have \(\ts=4085\). With \(\mathbb L=\Q(\pi)\),
\[
 \disc\Z[\pi]=-89\,991,\qquad
 \disc\Z[(\pi-1)/3]=-9\,999,\qquad \disc\OO_{\mathbb L}=-1\,111 .
\]
The conductors are \(9,3,1\). By Corollary~\ref{cor:classdivisibility},
\(22\mid h(-1111)\). A reduced form \((A,B,C)\) has
\(A\le\sqrt{1111/3}<20\) and \(3\nmid A\), as \(-1111\) is
a nonsquare modulo three. For each such \(A\) the congruence
\(B^2\equiv-1111\pmod{4A}\) gives at most \(2^{\omega(A)}\)
residues modulo \(2A\), where \(\omega(A)\) counts distinct prime
divisors. Indeed squarefreeness gives at most two roots at each
odd prime power. For \(2^a\Vert A\) with \(a>0\), the four roots
modulo \(2^{a+2}\) pair on reduction modulo \(2^{a+1}\).
Reduction picks at most one \(B\) per residue. Of the thirteen
possible \(A\), only \(10,14\) have two distinct prime factors.
Thus \(h(-1111)\le1+10\cdot2+2\cdot4=29\), so \(h(-1111)=22\). Formula~\eqref{eq:classorder} gives the remaining counts.
\begin{center}
\begin{tabular}{@{}rrrr@{}}
\toprule
\(\disc R\)&\(h(\disc R)\)&Cyclic orbits at \(d\)&\(\G\)-orbits at \(d\)\\
\midrule
\(-89\,991\)&264&0&0\\
\(-9\,999\)&88&88&4\\
\(-1\,111\)&22&22&1\\
\bottomrule
\end{tabular}
\end{center}
Thus \(110\) classes give \(461\,373\,330\) minimum words.
For the maximal order and the order of conductor three the indices
\([R:\Z[\beta]]\) are \(3,1\), respectively. Since \(3\mid9999\)
and \(\deg M_S=22\), Theorem~\ref{th:cubes} gives \(\nu(S)=4,1\)
and hence gcd degrees \(88,22\) in \eqref{eq:gcdcount}.
\end{example}

\subsection{A four-cycle of minimum orbits}\label{sec:five}

Join distinct minimum \(\G\)-orbits in Example~\ref{ex:22} if
a \(K\)-isogeny of degree five connects two of their curves.

\begin{proposition}\label{prop:fourcycle}
For \(m=22\) this graph consists of a four-cycle and an isolated
vertex corresponding to the maximal order. For the order \(R\)
of discriminant \(-9999\), the quotient
\(\Pic(R)/\langle[\pp_R]\rangle\simeq\Z/4\Z\)
is generated by the class of either prime above five.
\end{proposition}
\begin{proof}
Set \(\omega=(1+\sqrt{-9999})/2\), so \(R=\Z[\omega]\) and
\(\omega\bar\omega=2500\). Both two and five split in \(R\)
and are prime to the conductor. Put \(P=(2,\omega)\) and
\(L=(5,\omega)\). Up to conjugacy \(P=\pp_R\), so \([P]\)
has order \(22\) and the quotient has order \(88/22=4\).
Since \(\omega+\bar\omega=1\), we have \((\omega)=P^2L^4\).

If \([L]^2=[P]^i\), then \(2i\equiv-2\bmod22\). For
\(i\equiv-1\bmod22\) the ideal \(L^2P\) would be principal of
norm \(50\), impossible since \(50\) is not a square and
\(50<9999/4\). For \(i\equiv10\bmod22\) the ideal
\(L^2\bar P^{10}\) would be principal of norm \(25\cdot2^{10}\).
A generator would have even norm and lie outside \(2R\), since
\(P\) does not divide this ideal. Its residue modulo \(2R\) would
therefore be neither zero nor one, forcing its coefficient of
\(\omega\) to be odd. Writing it as \((u+v\sqrt{-9999})/2\) gives
\[
             u^2+9999v^2=102400,\qquad u,v\text{ odd}.
\]
For \(\abs v=1,3\) the two possible values of \(u^2\) are
\(92401,12409\), neither a square. Thus the image of \([L]\)
has order four.

The Frobenius polynomial reduces to \(X^2-1\) modulo five.
The two Frobenius eigenlines in \(E[5]\) are the only kernels of
\(K\)-isogenies of degree five. For either endomorphism ring \(R\)
the index \([R:\Z[\pi]]\) is prime to five. Thus the two primes
\((5,\pi\mp1)R\) have kernels \(E[5]\cap\ker(\pi\mp1)\), exactly
those lines. These inverse ideal
classes preserve the endomorphism ring and act in opposite
directions around the cycle on the nonmaximal stratum. On the
maximal stratum both give loops at the sole vertex. We omit
these loops in the simple graph.
\end{proof}

\begin{lemma}\label{lem:isog5}
For \(t,t'\in\X_\tau\), there is a \(K\)-isogeny of degree five
from \(E_t\) to \(E_{t'}\) if and only if there exists
\(r\in K\setminus\{0,1\}\) such that
\begin{equation}\label{eq:five}
                   t^2=r^5(r+1),\qquad (t')^2=r(r+1)^5 .
\end{equation}
\end{lemma}
\begin{proof}
Let the four nonzero points in the kernel have abscissas
\(A=x(P)\) and \(B=x(2P)\), each taken twice. They are nonzero
and distinct. By duplication,
\[
             t^2=A^4+A^2 B=B^4+B^2 A .
\]
Thus \(r=A+B\) belongs to \(K\) and \(AB=r^3\). Substituting
\(A^2=rA+r^3\) gives \(t^2=r^5(r+1)\).

Conversely, if \(r\) satisfies this first equation, the roots
\(A,B\) of \(X^2+rX+r^3\) are distinct and nonzero and satisfy
the two duplication identities. For a point \(P\) above \(A\)
one has \(x(2P)=B\) and \(x(4P)=A\). If \(4P=P\), then
\(2P=-P\), contrary to \(A\ne B\). Hence \(4P=-P\), and these
abscissas give a cyclic subgroup of order five stable under
Frobenius.

By \eqref{eq:oddquotient}, the parameter \(t_1\) of the quotient
satisfies
\[
 t_1=\frac{t^5}{(AB)^4},
 \qquad t_1^2=\frac{(t^2)^5}{r^{24}}=r(r+1)^5 .
\]
In the forward direction \(t_1=t'\), giving the second equation
in \eqref{eq:five}. Conversely, that equation implies \(t_1=t'\)
by injectivity of squaring. The quotient and \(E_{t'}\) have the
same trace, so \eqref{eq:countE} fixes the twist.
\end{proof}

\begin{example}[Separation by one intersection frequency]\label{ex:separation}
In degrees \(14\) and \(22\) choose \(\gamma\) as a root of
\(X^{14}+X^5+X^3+X+1\) and \(X^{22}+X+1\), respectively.
For each squaring orbit in \(\X_{\ts}\), take the least nonnegative
exponent \(i\) with \(t=\gamma^i\) in that orbit and set
\(S_i=\supp f_{t,1}\). At \(m=14\) the two orbits give
\(I_0(S_{237})=136\) and \(I_0(S_{1101})=122\).
At \(m=22\) the five values of \(I_1\) are distinct,
including the four for the order of conductor three. The last column lists
the neighbors in Proposition~\ref{prop:fourcycle} by exponent.
\begin{center}
\begin{tabular}{@{}rrrr@{}}
\toprule
\(i\)&\(I_1(S_i)\)&\(\nu(S_i)\)&Neighbors\\
\midrule
\(29\,421\)&\(1944\)&4&\(\varnothing\)\\
\(93\,525\)&\(2056\)&1&\(178\,359,\ 352\,155\)\\
\(178\,359\)&\(1974\)&1&\(93\,525,\ 320\,277\)\\
\(320\,277\)&\(2002\)&1&\(178\,359,\ 352\,155\)\\
\(352\,155\)&\(1904\)&1&\(93\,525,\ 320\,277\)\\
\bottomrule
\end{tabular}
\end{center}
To compute these frequencies, enumerate \(t=(v^4+v)^3\) for
\(v\notin\F_4\), assigning the trace \(-\psi(v^3)\Kl(t)\) to
each distinct image. All the values of
\(\Kl(t)=\sum_{x\ne0}\psi(1/x)\psi(tx)\) can be computed by
one additive Walsh transform. In \eqref{eq:quadratics} the parameter sets have sizes \(28,28\) for \(m=14\) and
\(110,154\) for \(m=22\). For each \((u,z)\) in the sum put
\(p=(t+u+z)/t\) and \(q=u/t\). If \(p=0\) the only root
is \(\sqrt q\). Otherwise take \(a=py\) for each solution of
\(y^2+y=q/p^2\).
Count each distinct root with \(a,1+a\in H_0\). Scanning the
admissible \(a\) for each \(u\) and testing
\((1+a)(t+u/a)\in\X_{\tau_\ell}\) gives the same counts.
For \(m=14\) direct intersection with all \(458\,724\) minimum
supports also gives the stated values. The last two columns
follow from \eqref{eq:gcdcount} and \eqref{eq:five}.
\end{example}

Proposition~\ref{prop:row} uses the parities of intersections
with individual translates. The frequencies in
Example~\ref{ex:separation} count intersections of specified
sizes with all minimum supports, without recording their labels. It remains open for which \(m\ge10\) the vector
\((I_\ell(S))_{\ell\ge0,\,d+6\ell<N-s}\) distinguishes all
permutation orbits of minimum supports.

\begingroup
\urlstyle{same}

\endgroup
\end{document}